\documentclass[aip,pof,reprint,amsmath,amssymb,longbibliography,showkeys]{revtex4-1}
\usepackage[T1]{fontenc}
\usepackage[utf8]{inputenc}
\usepackage{mathptmx}
\usepackage{graphicx}
\usepackage{needspace}
\usepackage{bm}
\usepackage{etoolbox}
\usepackage{xcolor}   

\makeatletter
\let\correspondence@format\frontmatter@RRAPformat
\def\@email#1#2{%
  \endgroup
  \patchcmd{\titleblock@produce}
    {\frontmatter@RRAPformat}
    {\correspondence@format{\produce@RRAP{*#1\href{mailto:#2}{#2}}}\frontmatter@RRAPformat}
    {}{}
}
\makeatother
\begin{document}
\title{Inferring Combustion Characteristics from High-Frequency Pressure Measurements in Rotating Detonation Combustors}
\author{Yingchen Shi}
\author{Wen Dai}
\author{Mingyang Bu}
\affiliation{School of Aerospace Engineering, Tsinghua University, Beijing 100084, China}

\author{Haocheng Wen*}
\email[email (Haocheng Wen): ]{wen@tsinghua.edu.cn}
\author{Bing Wang*}
\email[email (Bing Wang): ]{wbing@tsinghua.edu.cn}
\affiliation{Institute for Aero Engine, Tsinghua University, Beijing 100084, China}
\date{\today}
\begin{abstract}
Detonation and deflagration coexist and compete for fuel in the transient flow of rotating detonation combustors (RDCs). 
Their relative contributions to heat release affect combustor efficiency but are difficult to measure directly. 
In this study, different simulations have been designed and used to evaluate our previously proposed method that relates detonation wave propagation to heat release. 
The method uses wave speed and peak pressure extracted from high-frequency pressure signals to estimate the fractions of fuel consumed by parasitic combustion ahead of the detonation front, detonation, and commensal combustion behind the detonation front.
Across all considered simulation cases, the mean absolute difference relative to the Lagrangian particle-tracking estimates is 4.99 percentage points averaged over the three fractions and 3.94 percentage points for the detonation fraction.
The inversion method is then applied to measurements and analysis of rotating detonation combustor experiments. 
In the stable single-wave cases, as the oxidizer mass flow rate increases, the inferred parasitic combustion fraction increases and the commensal combustion fraction decreases.
At comparable oxidizer mass flow rate conditions, the inferred detonation fraction is higher for the stable single-wave cases with oxygen-enriched air (40\% oxygen by volume) than for the unstable cases with air. 
The detonation fraction increases with oxidizer mass flow rate in the stable single-wave cases but shows no clear trend with flow rate in the unstable cases.
Measured peak pressures are typically 15--35\% of the corresponding Chapman--Jouguet (CJ) pressures, and measured wave speeds are typically 65--85\% of the corresponding CJ speeds.
Across the combustors examined in the present experiments and in previous studies, the detonation fraction typically ranges from 0.2 to 0.6.
These results show that routine high-frequency pressure measurements can be used to estimate the combustion characteristics of RDCs, which is beneficial for the design and optimization of RDCs.

\end{abstract}
\maketitle
\par\smallskip
\begingroup\footnotesize
\noindent Copyright \copyright\ 2026 Author(s).
This article is distributed under a
\href{https://creativecommons.org/licenses/by-nc/4.0/}{Creative Commons Attribution-NonCommercial 4.0 International (CC BY-NC) License}.
\par\endgroup\smallskip

\section{Introduction}\label{sec:introduction}
Most conventional combustion systems rely on deflagration at nearly constant pressure, limiting further gains in performance.\cite{RamanARFM2023}
Detonation, characterized by a shock wave coupled to rapid heat release, travels supersonically relative to the fresh mixture,
which offers the prospect of pressure gain across the combustor and higher ideal thermal efficiency than deflagration.\cite{WINTENBERGER2006JPP}
The rotating detonation combustors (RDCs) sustain this process under continuous reactant supply as one or more detonation waves travel inside the combustor.\cite{RamanARFM2023} 
Rotating detonation has been demonstrated in rocket engines,\cite{SMITH2021JPP} ramjets,\cite{IVANOV2021AST} and turbine power systems.\cite{Bu2026AST}

The speed and pressure of the rotating detonation wave can depart from their ideal values, and both vary with equivalence ratio.\cite{SHEPARD2023UM}
Pressure signals recorded by sensors spaced around the annulus give the arrival time of the detonation front and the local pressure before and during its passage.\cite{SHI2025ATE}
Wave speed is usually compared with the Chapman--Jouguet (CJ) speed for the nominal fresh mixture.
The mean wave speed and its cycle-to-cycle variation depend on both combustor geometry and outlet conditions.\cite{ANAND2016IJHE,ZHU2025AA}
In hydrogen--air experiments, wave speeds could reach approximately 80\% of the CJ value across three fuel-injection configurations with an unconstricted exit.\cite{ANAND2016IJHE}
The hydrogen--air experiments conducted by Shepard\cite{SHEPARD2023UM} also illustrate that wave speed and pressure can depart from their respective ideal CJ values to different degrees.
Across the operating range of variable inlet, the measured wave speed was approximately 60--80\% of the corresponding CJ value.
The measured pressure ratio, defined as the peak pressure divided by the minimum pressure immediately before wave arrival, was at most 29\% of the ideal CJ pressure ratio.\cite{SHEPARD2023UM}
Interpreting the wave-speed and pressure deficits requires accounting for the state of the mixture ahead of the front and the amount of fuel consumed during its passage.\cite{ZHAO2021CNF}

Numerical simulations and optical measurements show that deflagration can occur both ahead of and behind the rotating detonation front.
As injection recovers after the detonation passes, fresh reactants mix with hot products from the preceding cycle.
The resulting deflagration ahead of the front, termed parasitic combustion, consumes some of the fresh fuel and alters the temperature and composition of the mixture encountered by the next front.\cite{SATO2021PCI,ChaconAIAA2019ParasiticCombustion}
Some portion of reactants may pass through the detonation front and burn behind the front.
This deflagration behind the front is termed commensal combustion.\cite{ZHAO2021CNF,chaconNonIdealPhenomenaRotating2020}
Cocks et al.\cite{COCKS2016AIAA} found that a larger share of the total heat release occurred at low pressure in the case with higher overall combustion efficiency.
In the simulations of Chen et al.,\cite{CHEN2025CNF} raising the inlet temperature improved overall fuel utilization while reducing the detonation fraction.
Numerical studies have estimated the detonation fraction by integrating the fuel consumption rate over regions where the local heat release rate exceeds the estimated threshold.\cite{ZHAO2021CNF}
Tracking individual fluid parcels resolves their thermochemical histories across front passage and has been used to identify deflagrative losses ahead of the front,\cite{Caleb2024PROCI}
which provide a valuable analysis method for the combustion characteristics of RDCs.
Optical diagnostics provide complementary evidence on where combustion occurs relative to the detonation front. 
The high-speed imaging could resolve reaction zones behind the leading detonation front.\cite{ATHMANATHAN2022CF}
Feleo et al.\cite{FeleoOHRAIAAForum} measured $\mathrm{OH}^{*}$ emission at a fixed station using collection lenses, a narrowband filter, and a fiber-coupled photomultiplier.
They estimated the relative contributions of parasitic combustion, detonation, and commensal combustion by integrating the phase-averaged signal over three intervals whose boundaries were identified empirically from the waveform.
Interpreting these local emission fractions as combustor-wide fuel consumption fractions assumes that the sampled region is representative and that all three regimes produce comparable $\mathrm{OH}^{*}$ emission per unit mass of fuel consumed.

High-frequency pressure records yield wave speed and peak pressure even when optical access is limited.
Thermochemical calculations show that parasitic combustion lowers peak pressure by reducing the density of the mixture ahead of the front.\cite{chaconNonIdealPhenomenaRotating2020}
In these calculations, wave speed responds primarily to heat release at the front.\cite{chaconNonIdealPhenomenaRotating2020}
Huff and Gamba\cite{HUFF2023ASFAIA} used Bayesian inference with Markov chain Monte Carlo sampling to estimate two loss parameters from wave speeds and pressure ratios across the front.
The inversion generally indicated more parasitic combustion than the optical analysis.
Guerrero and Gamba\cite{GUERRERO2026AIAA} estimated overall combustion efficiency from thrust measurements and combined this estimate with a reduced-order model to assess deflagration losses.
Our earlier method\cite{SHI2025ATE} estimated the parasitic and detonation fractions using a least-squares fit of modeled wave speed and peak pressure to measurements at prescribed inlet conditions.
In stable single-wave experiments, agreement with wall heat flux measurements provided an indirect check on the inferred fractions.
However, the accuracy of the inferred combustion fractions and the range of operating conditions over which these methods are reliable remain poorly quantified.

In this study, the numerical simulations have been used to evaluate the accuracy of the previously proposed method for inferring combustion fractions from high-frequency pressure signals.
The method has then been applied to measurements from a hydrogen-fueled RDC.
Section~\ref{sec:HRR Evaluation} describes domain integration, Lagrangian particle tracking, and pressure-signal inversion as three approaches for estimating combustion fractions.
Section~\ref{sec:Simulation Settings} presents the numerical model and the simulation cases used to examine the effects of injection characteristics.
Section~\ref{sec:results} examines how these conditions affect the flow field and the heat release distribution.
Fuel consumption along particle trajectories provides reference fractions for quantifying the deviation of each pressure-based estimate,
which validate the accuracy and reliability of the inversion method.
Section~\ref{sec:experimental-results} compares wave propagation and the inferred combustion fractions for the stable single-wave mode and the unstable modes.
Section~\ref{sec:conclusions} summarizes the main findings and contributions of this study.

\section{Evaluation Methods for Combustion Characteristics of RDC}\label{sec:HRR Evaluation}
The combustion characteristics within RDCs have been divided into three types~\cite{ChaconAIAA2019ParasiticCombustion,FeleoOHRAIAAForum,chaconNonIdealPhenomenaRotating2020,RamanARFM2023}: parasitic combustion, detonation combustion and commensal combustion.
Their fractions, expressed as fractions of the fuel consumption, are denoted $\hat{\omega}_1$, $\hat{\omega}_2$, and $\hat{\omega}_3$, respectively, and satisfy $\hat{\omega}_1+\hat{\omega}_2+\hat{\omega}_3=1$.
Three methods (A--C) have been used to assess RDC combustion characteristics in this study.
Method A uses global integral statistics to quantify the fraction of heat release attributable to detonation within the computational domain, which is the commonly used approach for assessing the combustion characteristics of RDCs~\cite{ZHAO2021CNF,SHAO2024PF,CHEN2025CNF,FAN2026ACTA}. 
Building on Method A, Method B uses Lagrangian particle tracking to separately quantify the parasitic and commensal fractions. 
Method C is intended for experimental measurements, which assesses the combustion characteristics using high frequency pressure signals. 
In this study, the numerical simulations therefore provide the reference for validating the accuracy and reliability of Method C.
The following sections describe the principles and calculation procedures of Methods A--C.

\subsection{Method A: Global Integral Statistics}
\label{sec:method-a}
In numerical simulations, the heat release rate is defined as:
\begin{equation}
  \dot{q}=-\sum_{k=1}^{N_s}\dot{\omega}_k\Delta h_{f,k}^{0},
  \label{eq:HRR_definition}
\end{equation}
where $\dot{\omega}_k$ is the species mass production rate and $\Delta h_{f,k}^{0}$ is the specific standard enthalpy of formation.
Following previous numerical studies~\cite{ZHAO2021CNF,Wenki_Thesis}, computational cells with $\dot{q}\geq\dot{q}_{\mathrm{th}}$ are classified as detonation regions, 
and the remaining cells as deflagration regions.
For the hydrogen--air mixtures considered in this study, the threshold is set to
$\dot{q}_{\mathrm{th}}=10^{12}\ \mathrm{J\,m^{-3}\,s^{-1}}$.
The evaluation and calculation process of the threshold value is listed in Appendix~\ref{app:threshold}. 
Note that the RDC combustion-fraction statistics of both Method A and Method B use this threshold.
The global detonation fraction can be estimated from volume-integrated fuel
consumption rates:\cite{ZHAO2021CNF,CHEN2025CNF,FAN2026ACTA}
\begin{equation}
  \hat{\omega}_2=
  \frac{\displaystyle\int_{\dot{q}\geq\dot{q}_{\mathrm{th}}}
    \dot{\omega}_{\mathrm{f}}\,\mathrm{d}V}
  {\displaystyle\int_{\Omega}\dot{\omega}_{\mathrm{f}}\,\mathrm{d}V},
  \label{eq:DetonationFraction_VolIntegral}
\end{equation}
where $\dot{\omega}_{\mathrm{f}}$ is the fuel consumption rate, and
$\Omega$ denotes the entire computational domain.
The complementary deflagration fraction, $1-\hat{\omega}_2$, merges the
parasitic and commensal contributions and therefore cannot separate them.

\subsection{Method B: Lagrangian Particle Tracking}
\label{sec:method-b}

Method B distinguishes the fuel consumption by parasitic combustion from that by commensal combustion by tracking individual fluid parcels over time.
Inert tracers are released from the inlet boundaries and tracked throughout their residence in the combustor.
They record the local heat release rate $\dot{q}(\bm{x}_p,t)$ and fuel consumption rate $\dot{\omega}_{\mathrm{f}}(\bm{x}_p,t)$ at their instantaneous positions.
At each time step, each parcel's fuel consumption is assigned to the detonation or deflagration class using the same threshold $\dot{q}_{\mathrm{th}}$ as in Method A.
The detonation fraction of particle $p$ over the tracking interval $[t_0,t_{\mathrm{end}}]$ is: 
\begin{equation}
  \hat{\omega}_{2,p}=
  \frac{\displaystyle\sum_{n}\dot{\omega}_{\mathrm{f}}^{(p,n)}
    \,\mathbf{1}[\dot{q}^{(p,n)}\geq\dot{q}_{\mathrm{th}}]\,\Delta t}
  {\displaystyle\sum_{n}\dot{\omega}_{\mathrm{f}}^{(p,n)}\,\Delta t},
  \label{eq:DetonationFraction_LPT}
\end{equation}
where $(p,n)$ indexes a sample taken by particle $p$ at time step $n$ and $\mathbf{1}[\cdot]$ is the indicator function. 
For a constant time step, the factor $\Delta t$ cancels between the numerator and denominator. 
Averaging $\hat{\omega}_{2,p}$ over all tracked particles provides an alternative estimate of the global detonation fraction $\hat{\omega}_2$.
The full recorded history of particle $p$ allows its deflagration fraction to be partitioned at $n_p^{\mathrm{th}}$, 
the first time step satisfying $\dot{q}^{(p,n)}\geq\dot{q}_{\mathrm{th}}$. 
This partition yields the particle's parasitic and commensal combustion fractions:
\begin{align}
  \hat{\omega}_{1,p}&=
  \frac{\displaystyle\sum_{n<n_p^{\mathrm{th}}}
    \dot{\omega}_{\mathrm{f}}^{(p,n)}\,\Delta t}
  {\displaystyle\sum_{n}\dot{\omega}_{\mathrm{f}}^{(p,n)}\,\Delta t},
  \label{eq:PreDetonationFraction_LPT}\\
  \hat{\omega}_{3,p}&=
  \frac{\displaystyle\sum_{n>n_p^{\mathrm{th}}}
    \dot{\omega}_{\mathrm{f}}^{(p,n)}\,\Delta t\,
    \mathbf{1}[\dot{q}^{(p,n)}<\dot{q}_{\mathrm{th}}]}
  {\displaystyle\sum_{n}\dot{\omega}_{\mathrm{f}}^{(p,n)}\,\Delta t},
  \label{eq:PostDetonationFraction_LPT}
\end{align}
The averages of the parasitic and commensal fractions over all tracked particles are denoted by $\hat{\omega}_1$ and $\hat{\omega}_3$, respectively. 
By construction, the three fractions partition fuel consumption and satisfy $\hat{\omega}_1+\hat{\omega}_2+\hat{\omega}_3=1$. 
Method B separately quantifies the fuel consumed by parasitic and commensal combustion, whereas Method A mentioned above combines both contributions in $1-\hat{\omega}_2$.

\subsection{Method C: High-Frequency Pressure Signal Inversion}
\label{sec:method-c}

High-frequency dynamic pressure measurements are widely used in rotating detonation experiments. 
The peak pressure $p_{\mathrm{det}}$ and wave speed $u_{\mathrm{det}}$ extracted from these signals depend on the state of the mixture ahead of the front and the heat release at the front.
These dependencies provide a basis for estimating the distribution of the combustion fractions within the combustor from pressure signals alone.
In Method C, the parasitic combustion is modeled as isobaric heat addition, with $\hat{\omega}_1$ determining the temperature and density of the mixture entering the wave. 
The fuel consumed within the wave defines an effective detonation equivalence ratio $\phi_{\mathrm{det}}=\phi\cdot\hat{\omega}_2$.
For this equivalence ratio, $p_{\mathrm{det}}$ and $u_{\mathrm{det}}$ are calculated using Chapman--Jouguet (CJ) theory with the Combustion Toolbox~\cite{Cuadra2026CombustionToolbox}. 
The complete forward model has already been described in our previous work~\cite{SHI2025ATE}.

\begin{figure}[!htbp]
  \centering
  \includegraphics[width=0.9\linewidth]{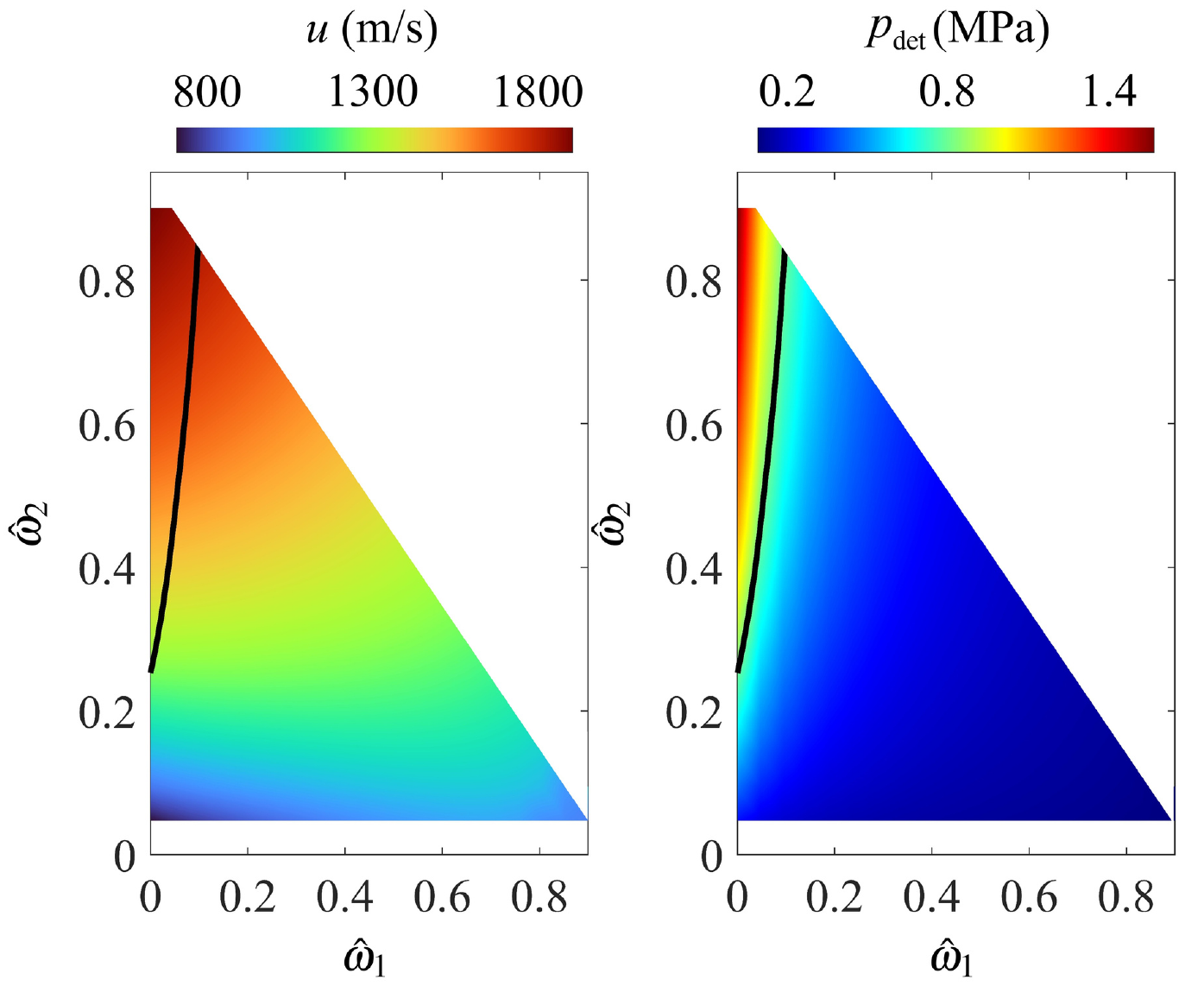}
  \caption{Dependence of the calculated detonation wave
  speed (left) and peak pressure (right) on the parasitic and detonation
  fractions $\hat{\omega}_1$ and $\hat{\omega}_2$.
  The solid curve marks the $p_{\mathrm{det}}=0.8$~MPa contour. The
  wave speed varies along this contour.}
  \label{fig:det-parameters-omega12}
\end{figure}

Figure~\ref{fig:det-parameters-omega12} shows the predicted detonation wave propagation characteristics across the $(\hat{\omega}_1,\hat{\omega}_2)$ parameter space. 
The peak pressure $p_{\mathrm{det}}$ is more sensitive to $\hat{\omega}_1$, decreasing from about 1.5 to below 0.8~MPa as $\hat{\omega}_1$ increases from 0 to 0.1. 
This decrease reflects the reduction in the density ahead of the front caused by parasitic preheating.
In contrast, the wave speed $u_{\mathrm{det}}$ is more sensitive to $\hat{\omega}_2$, which controls the heat release sustaining the wave.
The one-to-one mapping from $(\hat{\omega}_1,\hat{\omega}_2)$ to $(p_{\mathrm{det}},u_{\mathrm{det}})$ allows the two fractions to be uniquely determined from the measured peak pressure and wave speed.

In the reverse problem of solving the combustion characteristics of RDC based on the known propagation characteristics of detonation waves, 
the unknown parameter vector is $\mathbf{P}=[\hat{\omega}_1,\hat{\omega}_2]^{\mathsf T}$, and the target vector is $\mathbf{T}=[p_{\mathrm{det}},u_{\mathrm{det}}]^{\mathsf T}$. 
The inverse problem is solved by minimizing the squared residual between the predictions of the forward model $\mathbf{T}^{\mathrm{cal}}$ 
and the values extracted from the pressure signals $\mathbf{T}^{\mathrm{exp}}$:
\begin{equation}
  S(\mathbf{P})
  = \left\| \mathbf{T}^{\mathrm{cal}} - \mathbf{T}^{\mathrm{exp}} \right\|_2^2
  = \left( p_{\mathrm{det}}^{\mathrm{cal}} - p_{\mathrm{det}}^{\mathrm{exp}} \right)^2
  + \left( u_{\mathrm{det}}^{\mathrm{cal}} - u_{\mathrm{det}}^{\mathrm{exp}} \right)^2.
  \label{eq:InversionVariance}
\end{equation}
The minimization is performed using the Levenberg--Marquardt algorithm~\cite{levenberg1944method,marquardt1963algorithm}. 
The commensal fraction is then calculated from the normalization condition $\hat{\omega}_3=1-\hat{\omega}_1-\hat{\omega}_2$.

Table~\ref{tab:method-comparison} summarizes the capabilities of the above three methods. 
Methods A and B both rely on data from numerical simulations. 
Method A determines only the detonation fraction $\hat{\omega}_2$, whereas Method B quantifies all three fractions through Lagrangian particle tracking. 
Method C estimates all three fractions from high-frequency pressure signals and can therefore be applied to experimental measurements.

\begin{table}[!htbp]
  \caption{Capabilities of the combustion-characteristics evaluation methods used in
  this study. The last two columns indicate whether the method is
  applicable to simulation and to experimental measurements.}
  \label{tab:method-comparison}
  \begingroup
  \centering
  \setlength{\tabcolsep}{4pt}
  \begin{tabular}{lccccc}
    \hline\hline
    Method & $\hat{\omega}_1$ & $\hat{\omega}_2$ & $\hat{\omega}_3$ & Simulation & Experiment \\
    \hline
    A & $\times$ & $\checkmark$ & $\times$ & $\checkmark$ & $\times$ \\
    B & $\checkmark$ & $\checkmark$ & $\checkmark$ & $\checkmark$ & $\times$ \\
    C & $\checkmark$ & $\checkmark$ & $\checkmark^{*}$ & $\checkmark$ & $\checkmark$ \\
    \hline\hline
  \end{tabular}
  \endgroup
  \par\noindent\footnotesize
  \leftskip=0pt \rightskip=0pt \parfillskip=0pt plus 1fil
  $^{*}\hat{\omega}_3$ is obtained from the mass-conservation closure
  $\hat{\omega}_3=1-\hat{\omega}_1-\hat{\omega}_2$ using the solved
  fractions $\hat{\omega}_1$ and $\hat{\omega}_2$.
\end{table}

\section{Numerical Simulation Methods}\label{sec:Simulation Settings}

\subsection{Governing Equations and Numerical Methods}
\label{sec:governing-equations}

The JAX-based solver JANC\cite{WEN2026JANC} solves the two-dimensional,
unsteady, compressible multicomponent reactive Euler equations:
\begin{align}
  \frac{\partial \rho}{\partial t}
    + \nabla\cdot(\rho\bm{u}) &= 0, \label{eq:mass}\\
  \frac{\partial(\rho\bm{u})}{\partial t}
    + \nabla\cdot(\rho\bm{u}\otimes\bm{u}) + \nabla p &= 0,
    \label{eq:momentum}\\
  \frac{\partial(\rho E)}{\partial t}
    + \nabla\cdot[(\rho E+p)\bm{u}] &= 0, \label{eq:energy}\\
  \frac{\partial(\rho Y_k)}{\partial t}
    + \nabla\cdot(\rho Y_k\bm{u}) &= \dot{\omega}_k,
    \label{eq:species}
\end{align}
Here, $\rho$, $p$, and $\bm{u}$ denote density, pressure, and velocity, respectively. 
For species $k$, $Y_k$ is the mass fraction and $\dot{\omega}_k$ is the volumetric mass production rate.
For $N_s$ species, $k=1,\ldots,N_s-1$, and the remaining mass fraction is $Y_{N_s}=1-\sum_{k=1}^{N_s-1}Y_k$.
The specific total energy is $E=e+\lvert\bm{u}\rvert^2/2$, where $e$ is the specific internal energy and includes chemical formation energy. 
The mixture follows the ideal-gas equation of state $p=\rho RT$, where $R=R_u\sum_{k=1}^{N_s}Y_k/W_k$. 
Here, $R_u$ is the universal gas constant, and $W_k$ is the molar mass of species $k$. 
Species enthalpies and heat capacities are evaluated using piecewise NASA seven-coefficient polynomials from Cantera. 
Mixture properties are obtained by weighting the species values by their mass fractions. 
Temperature $T$ is obtained by iteratively solving $e=h-RT$, where $h$ is the mixture specific enthalpy.
The 9-species, 19-reaction mechanism of Hishida and Hayashi~\cite{Hayashi2012Simulation} is used to model hydrogen-air combustion in this study. 
Species source terms are evaluated using mass-action kinetics, including reversible reactions and third-body effects. 
Forward rate constants are given by $k_{fi}=A_iT^{n_i}\exp[-E_{a,i}/(R_uT)]$, where $A_i$, $n_i$, and $E_{a,i}$ are the pre-exponential factor, temperature exponent, and activation energy of reaction $i$, respectively. 
Operator splitting separates the flow and chemistry calculations, and the stiff source terms are integrated using the point-implicit method~\cite{Wenki_Thesis}.

The convective terms in Eqs.~\eqref{eq:mass}--\eqref{eq:species} are discretized using the finite-difference method. 
Piecewise linear reconstruction of the conserved variables is performed using the monotonic upstream-centered scheme for conservation laws (MUSCL)~\cite{vanLeer1979}. 
Interface fluxes are computed using the Harten--Lax--van Leer contact (HLLC) approximate Riemann solver~\cite{Toro1994HLLC}. 
The convective terms are advanced in time using a three-stage, third-order TVD Runge--Kutta scheme. 
The accuracy of the numerical method is verified by comparison with a one-dimensional ZND solution (Appendix~\ref{app:validation}).

Massless, inert Lagrangian tracers are passively advected with the flow and record the thermodynamic histories of fluid parcels without feedback to the gas phase~\cite{Caleb2024PROCI,Hiroaki2025POF}. 
Their trajectories satisfy $\mathrm{d}\bm{x}_p/\mathrm{d}t=\bm{u}_f(\bm{x}_p,t)$, where $\bm{x}_p$ is the position of tracer $p$ and $\bm{u}_f$ is the local gas velocity. 
Tracer positions are advanced using first-order forward Euler integration with the same time step as the gas-phase solver. 
The gas velocity at each tracer position is obtained by bilinear interpolation of cell-centered velocities. 
Scalar quantities, including density, pressure, and temperature, are sampled directly from the host cell. 
Tracers are removed from the tracking list when they leave the computational domain. 

\subsection{Physical model and boundary conditions}
\label{sec:physical-model}

\begin{figure}[!ht]
  \centering
  \includegraphics[width=1.00\linewidth]{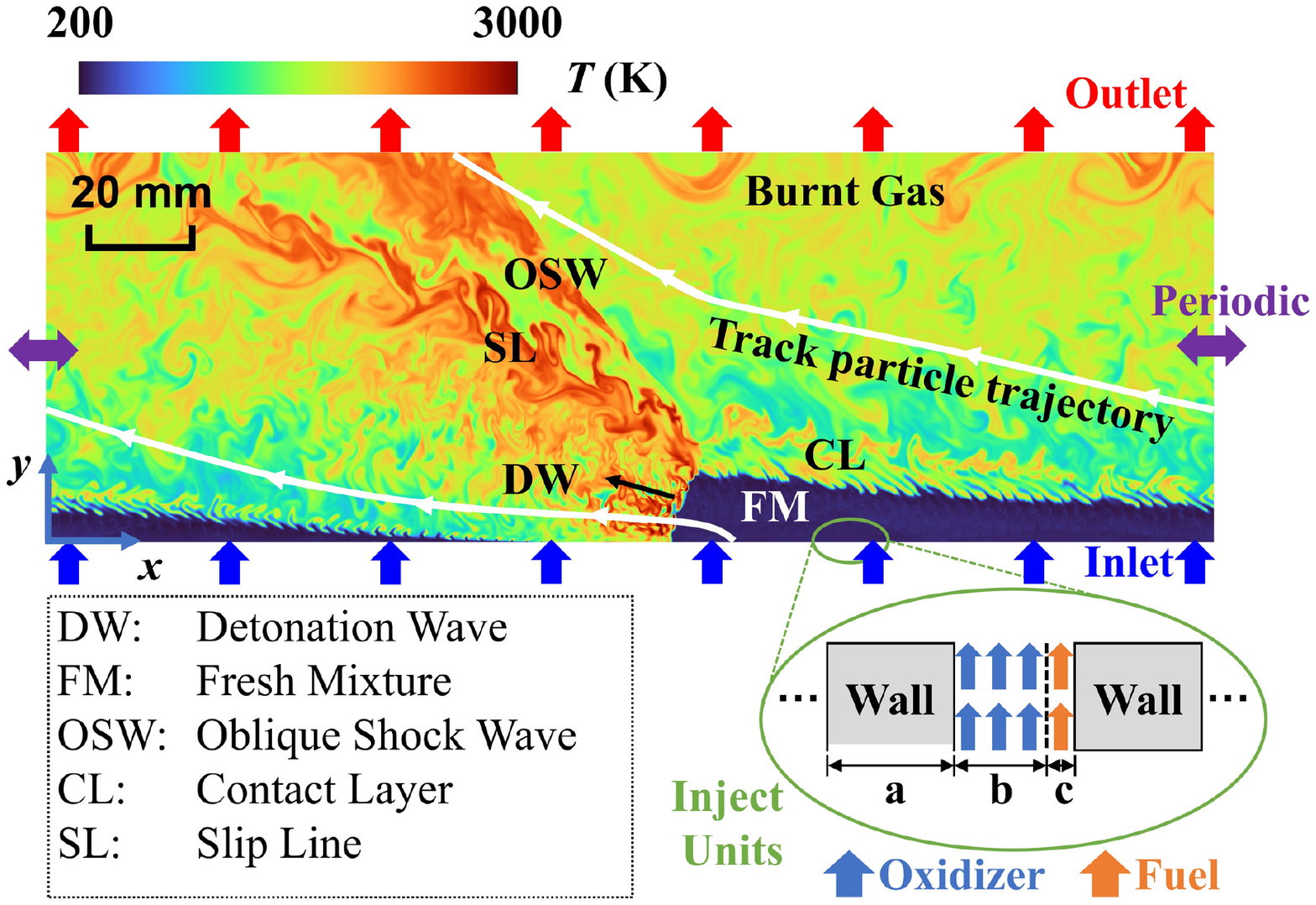}
  \caption{Computational domain, boundary conditions, and injector configuration.}
  \label{fig:computational-domain}
\end{figure}

Figure~\ref{fig:computational-domain} shows the two-dimensional domain obtained by unwrapping the annular combustor and neglecting radial flow. 
The domain spans 240~mm circumferentially ($x$) and 80~mm axially ($y$). 
Periodic boundary conditions couple the boundaries at $x=0$ and $x=240$~mm, while a nonreflecting outlet condition is imposed at $y=80$~mm. 
The domain is discretized using a uniform Cartesian grid with a spacing of $0.1$~mm. 
The grid-independence study supporting this choice is reported in Appendix~\ref{app:grid}. 

At $y=0$, injection is prescribed using the velocity inlet model of Fievisohn et al.~\cite{fievisohnRDE2017}, 
also used in subsequent rotating detonation simulations~\cite{WEN2022CF,WEN2023AST}. 
Conservation relations across a sudden expansion are solved iteratively for the inlet velocity and temperature using the plenum stagnation conditions, 
the ratio of the combustor area to the injection slot area, and local back pressure. 
The plenum stagnation pressure is fixed at 10~bar, the stagnation temperature is 280 or 400~K, and the area ratio is 7.5.
Premixed injection supplies hydrogen--air mixtures, whereas nonpremixed injection supplies hydrogen and air through separate ports. 
The repeating injector unit comprises a wall segment, an air port, and a hydrogen port, whose widths are denoted by $a$, $b$, and $c$, respectively. 
After the flow reaches a statistically steady state, one Lagrangian tracer is released from each inlet grid cell in the fuel injection regions.

Three circular numerical probes (A--C) emulate pressure sensors mounted on the combustor and sample the solution at their respective locations. 
The probes are located at $(x,y)=(50,3)$, $(50,6)$, and $(50,9)$~mm, respectively. 
Each probe has a diameter of $5.45$~mm, matching the effective sensing aperture diameter of the Kistler 603CAA piezoelectric pressure sensor.

\subsection{Simulation Conditions}
\label{sec:simulation-conditions}

In this study, five cases with different injection configurations and plenum stagnation temperatures are used to assess the combustion-characteristics evaluation methods 
under different mixing and combustion conditions, as shown in Table~\ref{tab:simulation-conditions}. 
Case~0 provides a premixed baseline, while Cases~1--3 use nonpremixed injection with increasing spatial nonuniformity.
Relative to Case~1, Case~2 increases the wall fraction within each injector unit, 
Case~3 further increases injector spacing by halving the number of units.
Case~4 retains the geometry of Case~3 and increases the stagnation temperature to promote ignition and parasitic combustion.
After statistically steady operation is established, the global inlet equivalence ratio is within $1\pm0.05$ for all cases.

\begin{table}[!htbp]
  \caption{Simulation conditions. $N$ is the number of injector units,
  $a:b:c$ is the wall-to-air-port-to-fuel-port width ratio defined in
  Fig.~\ref{fig:computational-domain}, and $T_0$ is the plenum stagnation
  temperature.}
  \label{tab:simulation-conditions}
  \centering
  \begingroup
  \setlength{\tabcolsep}{4pt}
  \begin{tabular}{clccc}
    \hline\hline
    Case & Injection & $N$ & $a:b:c$ & $T_0$ (K)\\
    \hline
    0 & Premixed    & --- & ---    & 280\\
    1 & Nonpremixed & 80  & 5:9:1  & 280\\
    2 & Nonpremixed & 80  & 20:9:1 & 280\\
    3 & Nonpremixed & 40  & 20:9:1 & 280\\
    4 & Nonpremixed & 40  & 20:9:1 & 400\\
    \hline\hline
  \end{tabular}
  \endgroup
\end{table}

\section{Discussion of Simulation Results}\label{sec:results}

\subsection{Analysis of Flow Field Characteristics}
\label{sec:FlowField}

\begin{figure}[!htbp]
  \centering
  \includegraphics[width=1.00\linewidth]{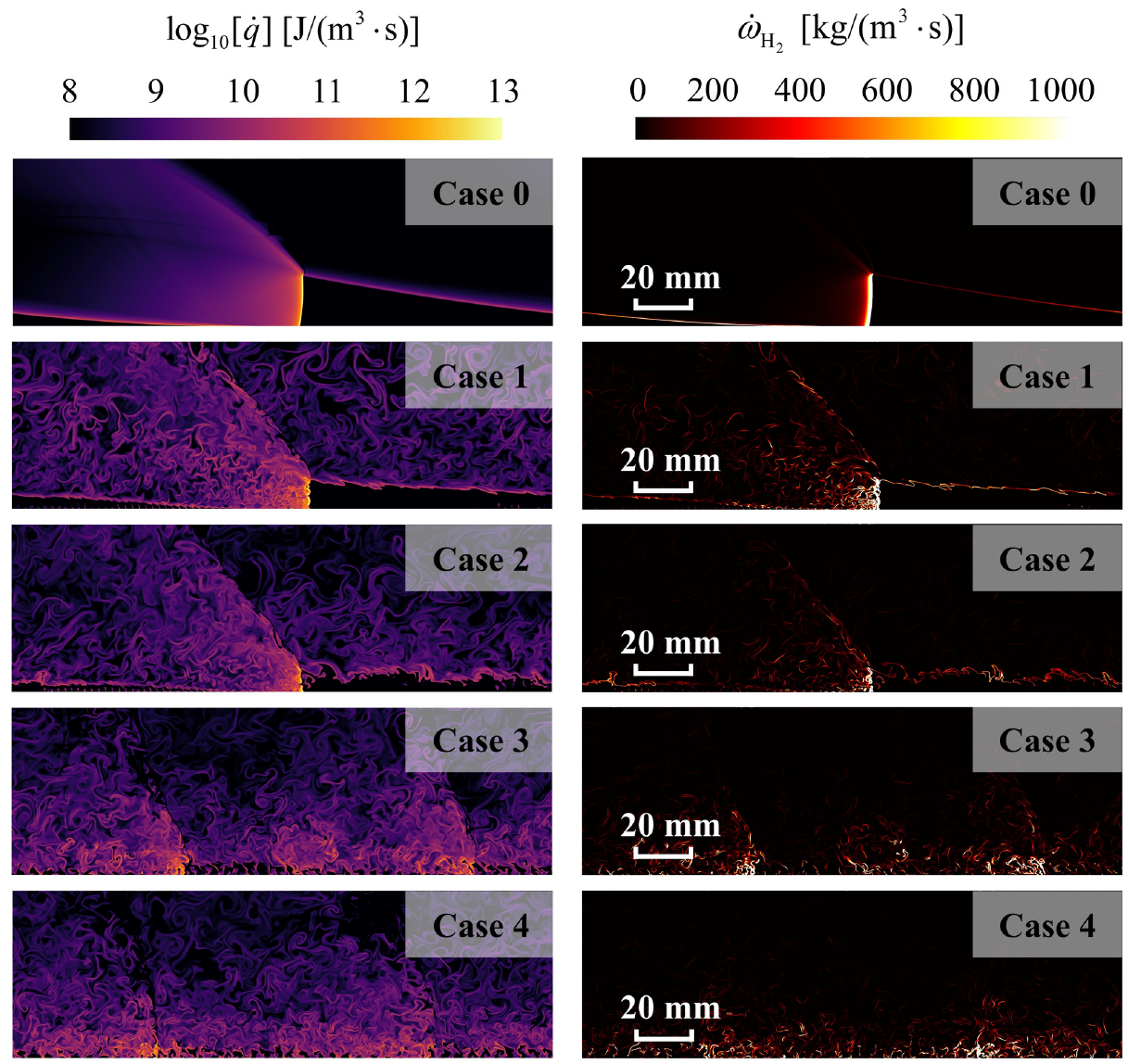}
  \caption{Instantaneous heat release rate $\log_{10}|\dot{q}|$ (left column)
  and fuel consumption rate (right column) of the rotating detonation flow
  for Cases~0--4.}
  \label{fig:heat-release-field}
\end{figure}

Figure~\ref{fig:heat-release-field} shows the instantaneous heat release rate and fuel consumption rate $\dot{\omega}_{\mathrm{f}}$ for all the cases.
In the premixed baseline (Case~0), the detonation front is smooth and sharply defined. 
The two fields have nearly identical spatial patterns, with high-rate regions concentrated in a narrow band along the detonation front.
In the nonpremixed Case~1, heat release and fuel consumption are more broadly distributed than in the premixed baseline.
Some hydrogen and air remain unreacted after the detonation passes and continue to mix and react, sustaining weak heat release and fuel consumption.
The momentum mismatch between the fuel and air jets wrinkles the contact layer between the fresh mixture and the burned gas. 
Increasing the wall fraction of each injector unit from 10 to 20 (Case~2) further increases the nonuniformity of the equivalence ratio ahead of the front.
The heat release and fuel consumption fields become more diffuse, and the wave peak pressure decreases.
Halving the number of injector units (Case~3) leads to a co-rotating two-wave mode with a markedly lower peak pressure. 
In this mode, heat release and fuel consumption are substantially enhanced ahead of and behind the detonation fronts, suggesting a larger deflagration fraction.
Increasing the plenum stagnation temperature to 400~K (Case~4) leaves the overall flow structure qualitatively unchanged. 
The detonation fronts are barely distinguishable in the heat release and fuel consumption fields, suggesting further reductions in detonation intensity and the contribution of detonation relative to deflagration.

\subsection{Analysis of Lagrangian Tracer Data}
\label{sec:Lagrangian-Tracer}

\begin{figure}[!htbp]
  \centering
  \includegraphics[width=1.0\linewidth]{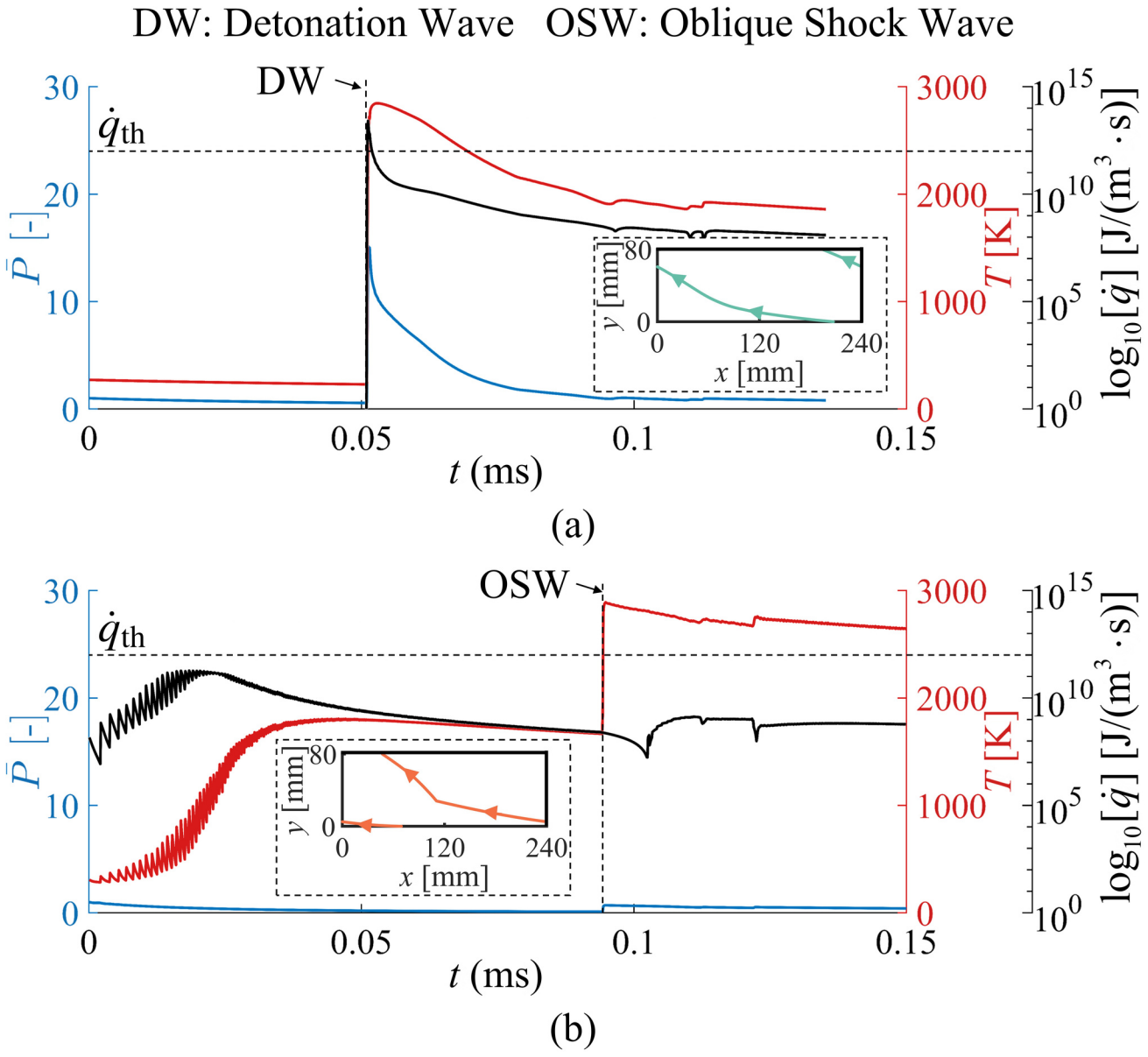}
  \caption{Lagrangian parameters of a particle that (a) has passed through the
  detonation wave and (b) has not: normalized pressure $\bar{P}$ (blue, left
  axis), temperature $T$ (red, right axis) and heat-release rate
  $\log_{10}|\dot{q}|$ (black, far-right axis). DW and OSW mark the detonation
  wave and the oblique shock wave. The dashed line is the detonation
  heat-release threshold $\dot{q}_{\mathrm{th}}$. The insets show the particle
  trajectories.}
  \label{fig:particle-det-undet}
\end{figure}

Figure~\ref{fig:particle-det-undet} shows the time histories of two representative particles released from the fuel inlet in Case~0, only one of which encounters the detonation wave.
Early in their trajectories, both particles record low, nearly steady values of pressure, temperature, and heat release rate.
For the particle in Fig.~\ref{fig:particle-det-undet}(a), all three quantities rise sharply together at wave passage about $0.05$~ms after the particle enters the domain, 
with the heat release rate peaks well above $\dot{q}_{\mathrm{th}}$.
For the particle that does not encounter the detonation wave [Fig.~\ref{fig:particle-det-undet}(b)], heat release begins upon domain entry and remains weak.
As the temperature rises gradually to about $1600$~K, $\dot{q}$ remains below $\dot{q}_{\mathrm{th}}$, so the reaction is classified as deflagration.
At about $0.09$~ms, an oblique shock passes the particle, and its temperature jumps to nearly the post-detonation peak on the other trajectory.
Although the pressure changes little, the timing of the temperature jump suggests that shock compression contributes to the heating.
Method~B distinguishes parasitic combustion ahead of the detonation front from commensal combustion behind it.

\begin{figure}[!htbp]
  \centering
  \includegraphics[width=1.00\linewidth]{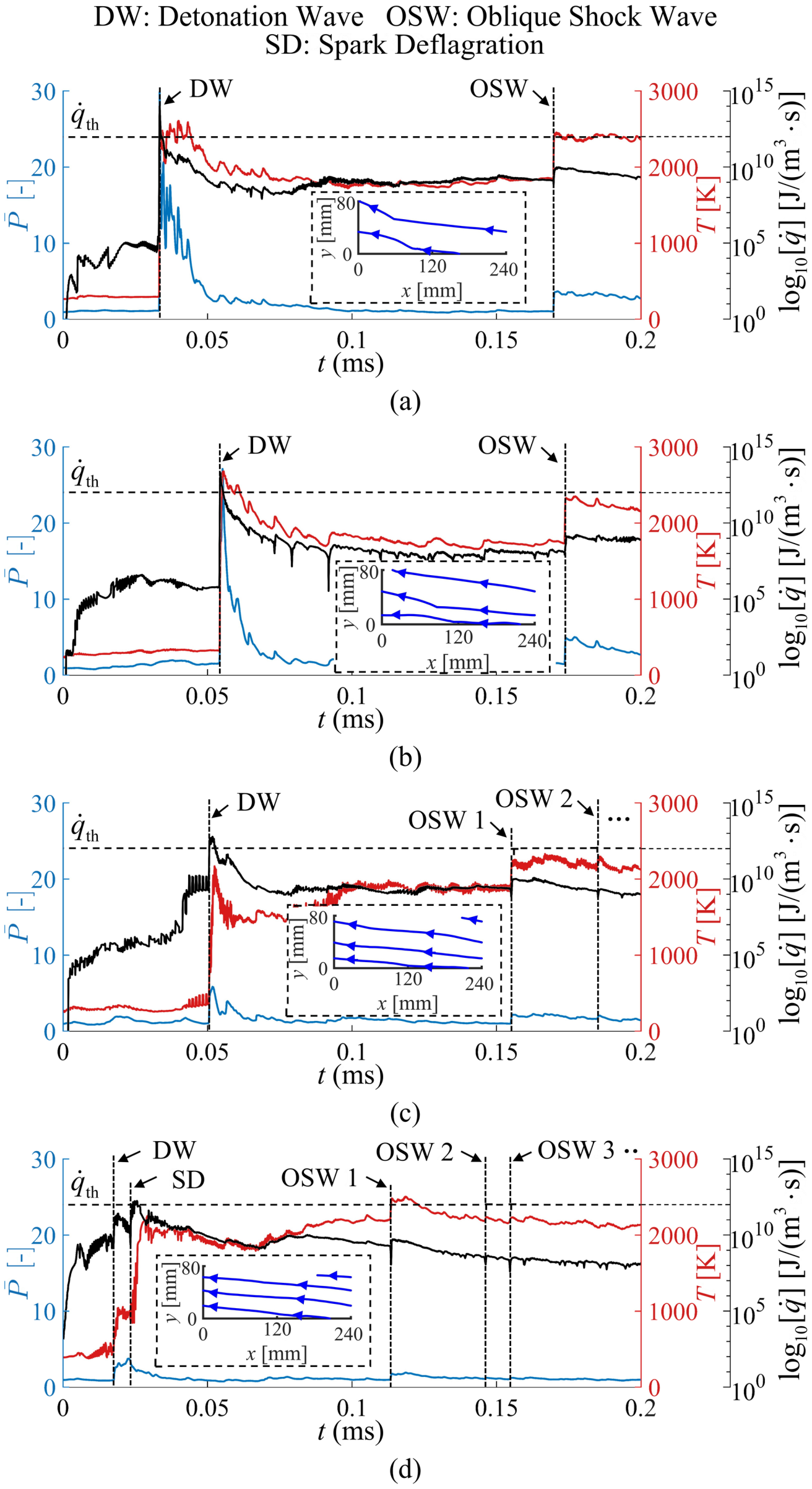}
  \caption{Lagrangian tracer-particle parameters of the rotating detonation
  flow: (a) Case~1, (b) Case~2, (c) Case~3 and (d) Case~4.}
  \label{fig:lagrange-tracer}
\end{figure}

Figure~\ref{fig:lagrange-tracer} shows the corresponding particle histories for the nonpremixed cases.
Detonation wave passage is again marked by simultaneous sharp rises in pressure, temperature, and heat release rate.
Parasitic combustion heat release is slightly higher in Case~1 than in Case~0, increases further in Case~2, and is highest in Case~4.
The pressure and temperature jumps across the detonation front are smaller in cases with greater injection nonuniformity, consistent with the weaker waves described above.
In the co-rotating two-wave mode in Case~3, the tracked particle encounters two additional oblique shocks (OSW~1 and OSW~2).
Each shock produces a small secondary rise in pressure and temperature.
During both shock passages, the heat release rate remains well below $\dot{q}_{\mathrm{th}}$, consistent with prior consumption of most of the available fuel.
In Case~4, one typical tracked particle crosses the wave without undergoing detonation.
A local deflagration (SD) follows shortly afterward, raising the temperature as the pressure falls.
The transient peak in heat release rate reaches $\dot{q}_{\mathrm{th}}$, so the threshold criterion assigns fuel consumption at that time to the detonation class.
The threshold-based detonation fraction for Case~4 can therefore include a contribution from deflagration behind the front.

\subsection{Analysis of Virtual Probe Data}
\label{sec:virtual-probe}

\begin{figure}[!htbp]
  \centering
  \includegraphics[width=\linewidth]{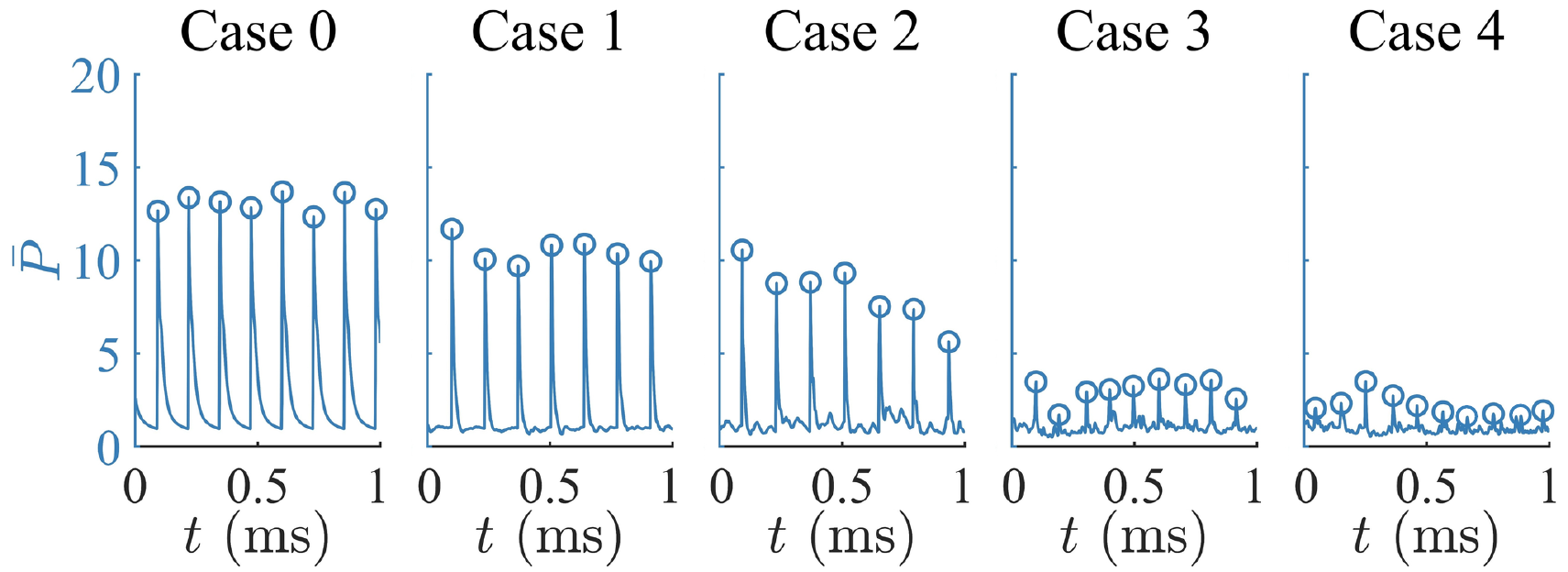}
  \caption{Normalized pressure $\bar{P}$ recorded by probe~A in
  Cases~0--4. The signal is normalized by the pressure ahead of the front, and
  the open circles mark the identified pressure peaks.}
  \label{fig:probe-pressure}
\end{figure}

Figure~\ref{fig:probe-pressure} compares the normalized pressure histories at probe~A for all the cases.
In the premixed baseline (Case~0), sharp pressure peaks recur at regular intervals and have nearly uniform heights, consistent with stable detonation propagation.
Cases with greater injection nonuniformity show lower peaks and greater cycle-to-cycle variation in peak height.
In the co-rotating two-wave mode of Case~3, the peaks are much more closely spaced and markedly lower.
Case~4 has the lowest peaks of the five cases with the highest plenum stagnation temperature.
The ordering of the cases by peak pressure agrees with the trend in wave strength inferred from the heat release fields and tracer histories.

\begin{figure}[!htbp]
  \centering
  \includegraphics[trim={1530.4bp 2280.6bp 1618.6bp 24.7bp}, clip,
                   width=0.9\linewidth]{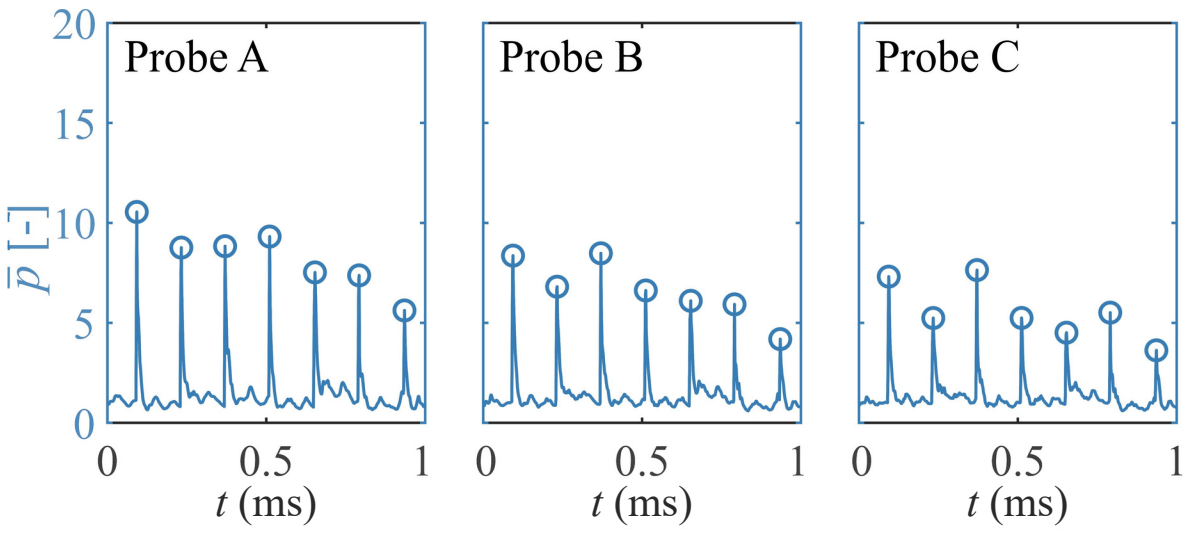}
  \caption{Normalized pressure $\bar{P}$ recorded by probes A--C in Case~2,
  the probes lie at the same circumferential position and move successively downstream.}
  \label{fig:probe-pressure-probes}
\end{figure}

Figure~\ref{fig:probe-pressure-probes} compares the pressure signals of probes A--C in Case~2.
The probes share a circumferential coordinate and are located at increasing axial distances from the inlet.
The mean peak pressure decreases from probe~A to probe~C.
Ahead of the front, hot products progressively heat the fresh gas as it moves downstream, and some of the fuel burns by deflagration before the front arrives.
This preheating and fuel consumption can weaken the detonation locally at downstream positions.
Part of the sensing area of probe~C lies beyond the axial extent of the detonation front, which can further reduce its recorded peak pressure.
In Method~C, the peak pressures and wave speed extracted from these records are used together as inputs to the inversion, 
and the robustness of the inversion method is further analyzed in subsequent sections based on the data recorded by probes A--C.

\subsection{Method Validation of Combustion Characteristics}
\label{sec:HRR-analysis}

\begin{figure}[!ht]
  \centering
  \includegraphics[width=0.95\columnwidth]{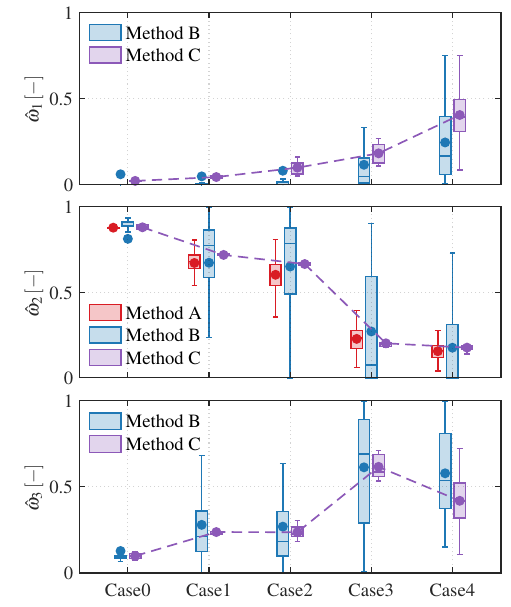}
  \caption{Comparison of the parasitic ($\hat{\omega}_1$), detonation
  ($\hat{\omega}_2$), and commensal ($\hat{\omega}_3$) combustion fractions
  across Cases~0--4.}
  \label{fig:heat-release-statistics}
\end{figure}

Figure~\ref{fig:heat-release-statistics} compares the combustion fractions estimated by each method for Cases~0--4.
The estimates are displayed as box plots rather than as error bars.
For each box, the lower and upper edges mark the first and third quartiles ($Q_1$ and $Q_3$), so the box spans the interquartile range (IQR). The line inside the box marks the median, and the whiskers extend to the most extreme estimates lying within $1.5\times$IQR of the quartiles.
The filled circles mark the mean of each case, with one color per method.
Method~B serves as the reference, as it uses fuel consumption histories along individual particle trajectories to separate the three combustion contributions.
The detonation fraction $\hat{\omega}_2$ decreases monotonically from Case~0 to Case~4.
From Case~2 onward, a large fraction of the parcels tracked in Method~B have $\hat{\omega}_{2,p}=0$.
Both above observations are consistent with the weakening of the detonation wave seen in the flow fields and tracer histories.
The close agreement between Methods~A and~B in all five cases shows that domain integration and particle tracking yield consistent estimates of $\hat{\omega}_2$ under the same local heat release rate threshold.
Method~C also agrees with Method~B and gives the narrowest distribution of $\hat{\omega}_2$ among the three methods.

Method~A combines parasitic and commensal combustion into a single deflagration fraction, so the comparison of $\hat{\omega}_1$ and $\hat{\omega}_3$ is limited to Methods~B and~C.
The parasitic fraction $\hat{\omega}_1$ increases from Case~0 to Case~4, while the detonation fraction $\hat{\omega}_2$ decreases.
Method~C captures both trends and gives higher $\hat{\omega}_1$ estimates than Method~B in Cases~2--4.
The inversion model represents heating ahead of the front as heat addition from parasitic combustion.
Heating by entrained hot products can therefore be interpreted as additional fuel consumption ahead of the front.
Method~C obtains the commensal fraction from the fuel balance $\hat{\omega}_3=1-\hat{\omega}_1-\hat{\omega}_2$.
The two estimates of $\hat{\omega}_3$ agree within 4.2 percentage points in Cases~0--3.
In Case~4, the higher estimate of both $\hat{\omega}_1$ and $\hat{\omega}_2$ lowers $\hat{\omega}_3$.

Table~\ref{tab:method-deviation-summary} summarizes the deviations of the Method~C estimates from the Method~B reference values.
Across the five cases, the mean absolute differences (MADs) are 5.72, 3.94, and 5.31 percentage points for $\hat{\omega}_1$, $\hat{\omega}_2$, and $\hat{\omega}_3$, respectively.
The largest absolute deviation in $\hat{\omega}_2$ is 6.92 percentage points in Case~3.
The largest deviations in $\hat{\omega}_1$ and $\hat{\omega}_3$ occur in Case~4, where the deviation in $\hat{\omega}_1$ propagates to $\hat{\omega}_3$ through the fuel balance.
For the representative particle in Fig.~\ref{fig:lagrange-tracer}(d), substantial heat release occurs after the pressure front has passed, suggesting local decoupling between the leading shock and the reaction zone.
Under these conditions, the CJ-based inversion may fail to distinguish reliably between fuel consumption ahead of and behind the front.
The weak pressure peaks observed in Case~4 (Fig.~\ref{fig:probe-pressure}) are more susceptible to misidentification or omission in practical measurements.
In two-wave operation, such misidentifications can cause peaks from different waves to be paired, biasing the estimated wave speed.
In the premixed and nonpremixed Cases~0--3, the pressure peaks are well resolved (Fig.~\ref{fig:probe-pressure}), and all three inferred fractions differ from their reference values by less than 7\%.
The comparison supports the use of pressure-based inversion to estimate combustion fractions when the pressure peaks are well resolved.

\begin{table}[!htbp]
  \caption{Absolute differences between the mean combustion fractions from
  Methods~C and~B in Fig.~\ref{fig:heat-release-statistics}, in percentage points.
  Each MAD averages over Cases~0--4. The overall MAD
  averages over the three fractions.}
  \label{tab:method-deviation-summary}
  \centering
  \begin{tabular}{lcccccc}
    \hline\hline
     & Case 0 & Case 1 & Case 2 & Case 3 & Case 4 & MAD\\
    \hline
    $|\Delta\hat{\omega}_1|$ & 3.85 & 0.39 & 1.79 & 6.63 & 15.94 & 5.72\\
    $|\Delta\hat{\omega}_2|$ & 6.73 & 4.56 & 1.46 & 6.92 &  0.04 & 3.94\\
    $|\Delta\hat{\omega}_3|$ & 2.88 & 4.18 & 3.25 & 0.29 & 15.97 & 5.31\\
    \hline
    Overall MAD & \multicolumn{5}{c}{---} & 4.99\\
    \hline\hline
  \end{tabular}
\end{table}

\begin{table}[!htbp]
  \caption{Combustion fractions (\%) inferred by Method~C from
  high-frequency pressure signals at virtual probes A--C. $\Delta$ is the
  range (maximum minus minimum) of the tabulated probe estimates in
  percentage points.}
  \label{tab:method-c-probe-comparison}
  \centering
  \setlength{\tabcolsep}{4.5pt}
  \begin{tabular}{lcccccc}
    \hline\hline
      & Probe & Case 0 & Case 1 & Case 2 & Case 3 & Case 4\\
    \hline
    $\hat{\omega}_1$ & A        &  2.2 &  4.5 &  9.9 & 18.2 & 40.5\\
                     & B        &  1.4 &  4.5 & 10.2 & 18.3 & 37.5\\
                     & C        &  0.6 &  4.2 & 10.5 & 18.0 & 35.8\\
                     & $\Delta$ &  1.6 &  0.3 &  0.6 &  0.3 &  4.7\\
    \hline
    $\hat{\omega}_2$ & A        & 87.9 & 71.8 & 66.5 & 20.2 & 17.6\\
                     & B        & 87.3 & 71.8 & 66.6 & 20.1 & 17.5\\
                     & C        & 86.7 & 71.7 & 66.8 & 20.1 & 17.4\\
                     & $\Delta$ &  1.2 &  0.1 &  0.3 &  0.1 &  0.2\\
    \hline
    $\hat{\omega}_3$ & A        &  9.9 & 23.8 & 23.6 & 61.6 & 41.9\\
                     & B        & 11.3 & 23.7 & 23.2 & 61.6 & 44.9\\
                     & C        & 12.8 & 24.1 & 22.7 & 61.9 & 46.7\\
                     & $\Delta$ &  2.9 &  0.4 &  0.9 &  0.3 &  4.8\\
    \hline\hline
  \end{tabular}
\end{table}
Table~\ref{tab:method-c-probe-comparison} compares the combustion fractions inferred by Method~C using high-frequency pressure signals at three virtual probes (A--C) along the axial ($y$) direction.
Within each of Cases~0--3, the range across probes is at most $2.9$ percentage points for each fraction.
The detonation fraction $\hat{\omega}_2$ is the least sensitive to probe location, varying by at most $1.2$ percentage points across probes in any case.
In Case~4, which has the weakest detonation wave, $\hat{\omega}_1$ decreases by $4.7$ percentage points from probe~A to probe~C, while $\hat{\omega}_2$ changes by only $0.2$ percentage points.
Through the fuel balance $\hat{\omega}_3=1-\hat{\omega}_1-\hat{\omega}_2$, the decrease in $\hat{\omega}_1$ accounts for most of the $4.8$-percentage-point increase in $\hat{\omega}_3$.
In the forward model calculation results (Fig.~\ref{fig:det-parameters-omega12}), wave speed is more sensitive to $\hat{\omega}_2$, while peak pressure is more sensitive to $\hat{\omega}_1$.
The wave speed varies little across the three axial probe positions, consistent with the small differences in inferred $\hat{\omega}_2$.
The Case~2 probe records show that peak pressure decreases monotonically downstream (Fig.~\ref{fig:probe-pressure-probes}), so probe location can affect the inferred $\hat{\omega}_1$.
It can be inferred from Fig.~\ref{fig:det-parameters-omega12} that the change in inferred $\hat{\omega}_1$ depends on the local slope of the pressure response at nearly fixed wave speed.
The response is steep at small $\hat{\omega}_1$, so a given peak pressure difference shifts the inferred fraction only slightly.
At larger $\hat{\omega}_1$, the response flattens and the same pressure difference produces a larger shift.
This reduced pressure sensitivity is consistent with the greater probe dependence in Case~4, which has the largest parasitic fraction.
It can also contribute to the larger deviation from the reference in Case~4 (Table~\ref{tab:method-deviation-summary}).

The simulation results show that the pressure-signal inversion estimates the detonation fraction most accurately among the three combustion fractions, with a MAD of 3.94 percentage points.
In the premixed and nonpremixed cases with well-resolved pressure peaks (Cases~0--3), the parasitic and commensal fractions likewise differ from the particle-tracking estimates by less than 7 percentage points.
The method is limited mainly under very weak wave conditions, where the leading shock can decouple from the main heat-release zone and weak pressure peaks are more likely to be missed or paired incorrectly in practical measurements.
For typical RDC operating conditions, in which pressure peaks can be reliably identified and the shock remains coupled to heat release, the high-frequency pressure inversion can therefore quantify all three combustion fractions and provide a basis for the experimental analysis that follows.

\section{Discussion of Experimental Results}\label{sec:experimental-results}

\subsection{Analysis of detonation wave propagation characteristics}
\label{sec:DW-propagation}

The experiments were carried out in an annular combustor with an inner diameter
of $55$~mm, an outer diameter of $75$~mm and a length of $78$~mm, operated with
nonpremixed injection. The facility and the measurement arrangement have been
described previously.~\cite{SHI2025ATE,Bu2026AST}
Air or oxygen-enriched air with an oxygen volume fraction of $40\%$ was used as
the oxidizer, with an oxidizer mass flow rate of $70$--$160$~g/s and an
equivalence ratio of $0.4$--$1$.
Four high-frequency piezoelectric sensors (Kistler 603CAA) were mounted on
the outer wall and distributed uniformly around the circumference.

The records of the four sensors are normalized, mapped onto the
circumferential coordinate, interpolated between neighboring stations and
assembled into a $\theta$--$t$ diagram, from which the number, direction, speed
and stability of the detonation waves can be read directly.~\cite{Haocheng_Thesis,SHI2025CNF}
With air as the oxidizer, the combustor operates in an unstable mode for all conditions examined, 
whereas with $40\%$ oxygen-enriched air it sustains a stable single wave in all conditions, reflecting the modulation of the
propagation mode by the oxygen fraction.~\cite{XiePROCI2019}
In all the experiments, well-defined pressure peaks can be extracted from the
high-frequency pressure signals.

\begin{figure}[!htbp]
  \centering
  \includegraphics[trim={46.8bp 24.8bp 56.2bp 27.8bp}, clip,
                   width=\linewidth]{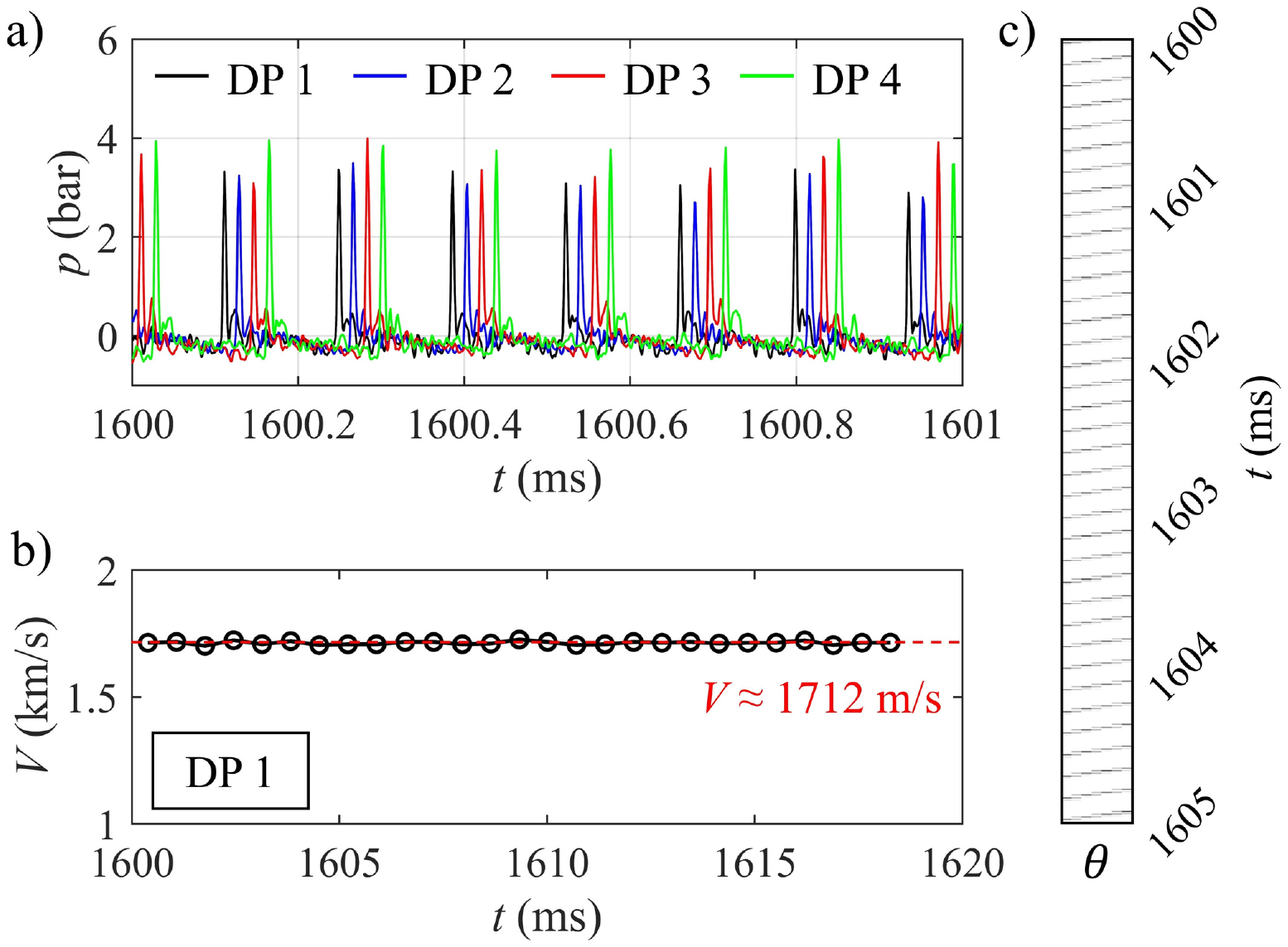}
  \caption{Combustion characteristics of the hydrogen combustor in the stable
  single-wave mode ($\dot{m}_{\mathrm{o}}=69$~g/s, $\phi=0.60$):
  (a) pressure signals, (b) wave speed, and
  (c) $\theta$--$t$ diagram.}
  \label{fig:single-wave-showcase}
\end{figure}

Figure~\ref{fig:single-wave-showcase} shows a representative combustion characteristics at stable single-wave case.
The pressure spectrum contains a single narrow band near $7265$~Hz whose
frequency varies little with time. 
The sensors record periodic peaks of about $4$~bar that appear successively at a constant interval, and the wave
speed obtained from the time of flight around the outer wall is steady at
$1712$~m/s.
For this mixture at $1$~bar, $300$~K and $\phi=0.60$, the CJ state
corresponds to $15.5$~bar and $2016$~m/s, so the measured peak pressure
and wave speed are deficient by $72\%$ and $15\%$, respectively.

\begin{figure}[!htbp]
  \centering
  \includegraphics[trim={34.8bp 20.2bp 46.6bp 22.8bp}, clip,
                   width=\linewidth]{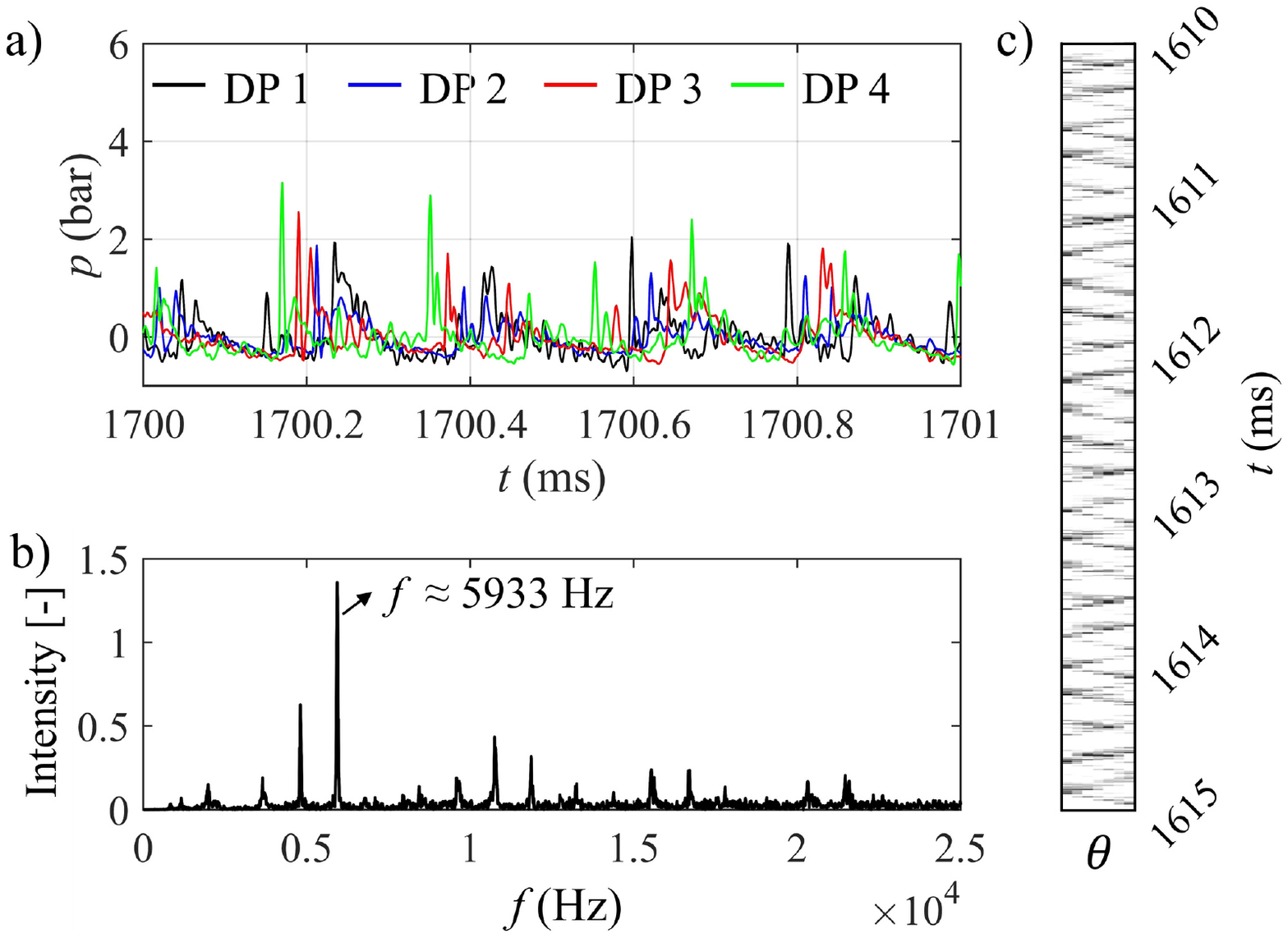}
  \caption{Combustion characteristics of the hydrogen combustor in the
  counter-rotating two-wave mode ($\dot{m}_{\mathrm{o}}=110$~g/s,
  $\phi=0.62$): (a) pressure signals, (b) spectrum, and
  (c) $\theta$--$t$ diagram.}
  \label{fig:unstable-showcase}
\end{figure}

\begin{figure}[!htbp]
  \centering
  \includegraphics[trim={27.1bp 20.7bp 18.6bp 25.9bp}, clip,
                   width=\linewidth]{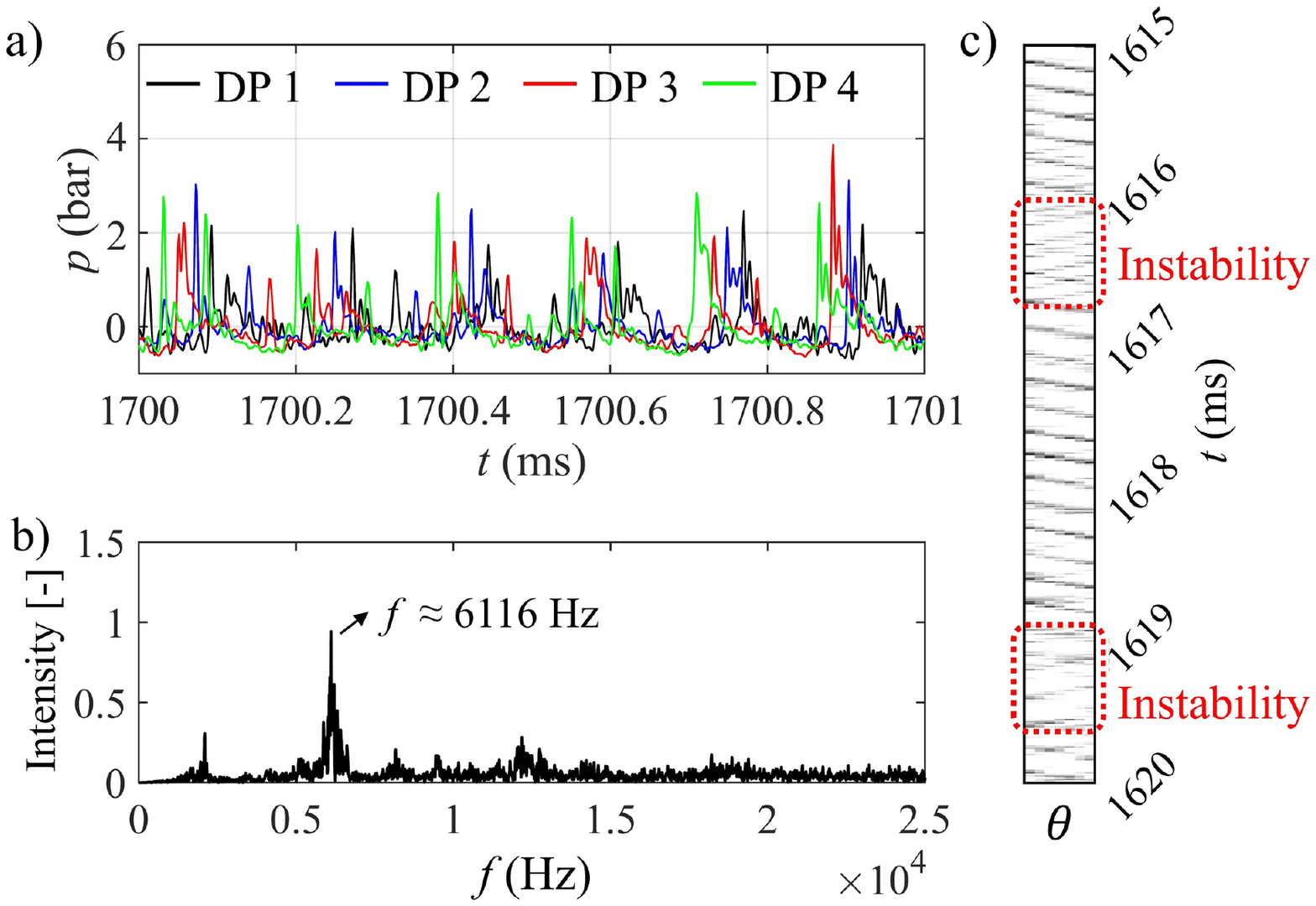}
  \caption{Combustion characteristics of the hydrogen combustor in the
  intermittently unstable single-wave mode ($\dot{m}_{\mathrm{o}}=125$~g/s,
  $\phi=0.78$): (a) pressure signals, (b) spectrum,
  and (c) $\theta$--$t$ diagram, in which the dashed frames mark the intervals
  of instability.}
  \label{fig:unstable-single}
\end{figure}

In this study, there were two unstable modes observed with air as the oxidizer.
In the counter-rotating two-wave mode of
Fig.~\ref{fig:unstable-showcase}, the collision point of the two fronts wanders
irregularly, the peak pressure oscillates, and local extinction is followed by
re-initiation. The pressure spectrum contains several components, among which
the one near $f\approx5933$~Hz is comparatively stable but of fluctuating strength.
In the other mode (Fig.~\ref{fig:unstable-single}), a single wave dominates
but is repeatedly perturbed. The combustor passes through short intervals of
chaotic wave structure before recovering, so the instability is intermittent
rather than sustained. The spectrum is dominated by a single component near
$f\approx6116$~Hz whose frequency and strength fluctuate more strongly.
Because the fronts collide and extinguish, individual wave speeds are not well
defined, and the mean characteristic speed is instead obtained from the dominant
frequency of the pressure spectrum.
Relative to the corresponding Chapman--Jouguet states, the peak pressure and wave
speed are deficient by $80\%$ and $19\%$ in the first mode and by $78\%$ and
$22\%$ in the second mode shown in Fig.~\ref{fig:unstable-showcase} and Fig.~\ref{fig:unstable-single} respectively.

\subsection{Analysis of combustion characteristics}
\label{sec:heat-release}

The piezoelectric sensors record the pressure peaks of the sweeping wave but
not the inlet state of the flow.
The inlet pressure is therefore evaluated from a quasi-one-dimensional isentropic
model combined with a convergent--divergent injector model, with mass, momentum
and energy conservation enforced across the characteristic sections, as
described previously.~\cite{SHI2025ATE}
Because the effluent composition was not measured, the combustion is assumed to
be constrained only by the available oxygen, so that the three fractions satisfy:
\begin{equation}
  \hat{\omega}_1+\hat{\omega}_2+\hat{\omega}_3
  =\min\left(\frac{\dot{m}_{\mathrm{o}}\Phi_{\mathrm{st}}}{\dot{m}_{\mathrm{f}}},1\right),
  \label{eq:omega3-experiment}
\end{equation}
where $\Phi_{\mathrm{st}}$ is the stoichiometric fuel-to-oxidizer mass ratio.

\begin{figure}[!htbp]
  \centering
  \includegraphics[trim={13.4bp 95.5bp 7.0bp 94.6bp}, clip,
                   width=0.9\linewidth]{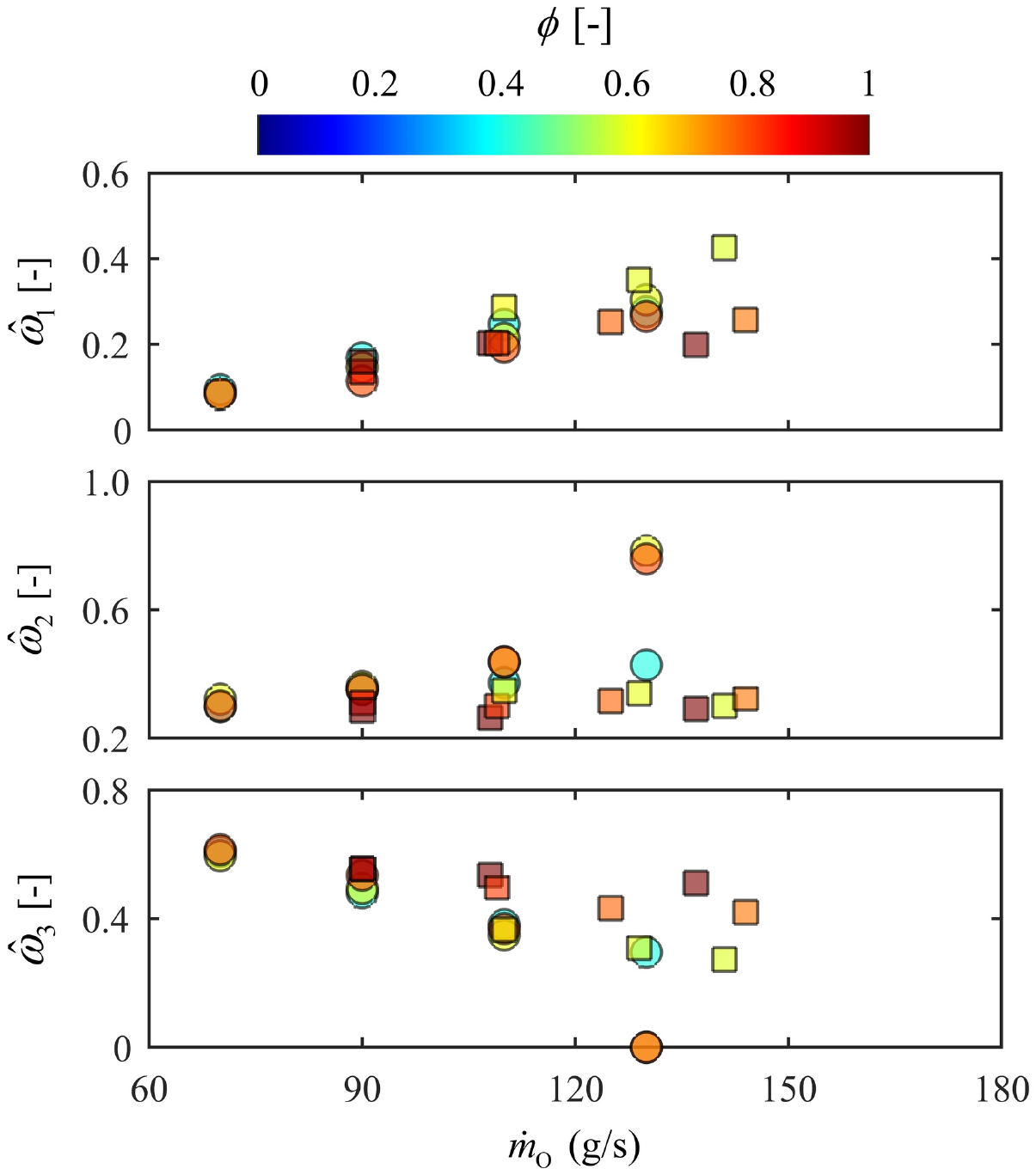}
  \caption{Parasitic ($\hat{\omega}_1$), detonation ($\hat{\omega}_2$) and
  commensal ($\hat{\omega}_3$) fractions of the hydrogen combustor evaluated
  from the pressure signals of all experimental cases. Circles denote
  $40\%$ oxygen-enriched air and squares denote air, and the color encodes the
  equivalence ratio.}
  \label{fig:heat-release-exp}
\end{figure}

Figure~\ref{fig:heat-release-exp} collects the three fractions for all hydrogen
cases. Circles and squares denote $40\%$ oxygen-enriched air and air respectively, and the color encodes the equivalence ratio.
The wave speeds entering the inversion are evaluated at the mean radius of the annulus.
In the stable single-wave cases, $\hat{\omega}_1$ increases and $\hat{\omega}_3$
decreases with the oxidizer mass flow rate, a dependence that has also been
reported previously.\cite{FeleoOHRAIAAForum} In the unstable cases, these trends
are weaker and less regular.
In the present combustor, a higher flow rate is expected to strengthen the jet
shear, the roll-up of the interface and the turbulent mixing. The periodic
pressure gradient, together with the jet-induced vortices, can then enhance the
entrainment of hot products and active radicals into the fresh mixture ahead of
the front, promoting parasitic combustion.

In the stable single-wave cases at nominal equivalence ratios of 0.6 and 0.8,
the mean circumferential wave speed increased by approximately 14\% and 11\%,
respectively, as the nominal oxidizer mass flow rate rose from 110 to 130~g/s.
The inferred detonation fraction increased in both cases, consistent with the
sensitivity of Method~C to wave speed. At a fixed wave number and propagation
mode, the mean wave speed can increase with reactant mass flow rate, with a
sensitivity that depends on the combustor configuration.\cite{Sato2021ShockWaves,Bach2020CF,Xia2019ETFS}
Also for the combustors with single-sided injection, hot products can recirculate along
the inner body and form a layer that laterally confines the detonation.\cite{SATO2021PCI}
Under suitable confinement conditions, a precursor shock in this layer can
overdrive the detonation.\cite{Wahba2026} If this interaction raises the wave
speed, the CJ-based inversion may interpret part of the speed increase as an
increase in the detonation fraction.

\begin{figure}[!htbp]
  \centering
  \includegraphics[width=1.0\linewidth]{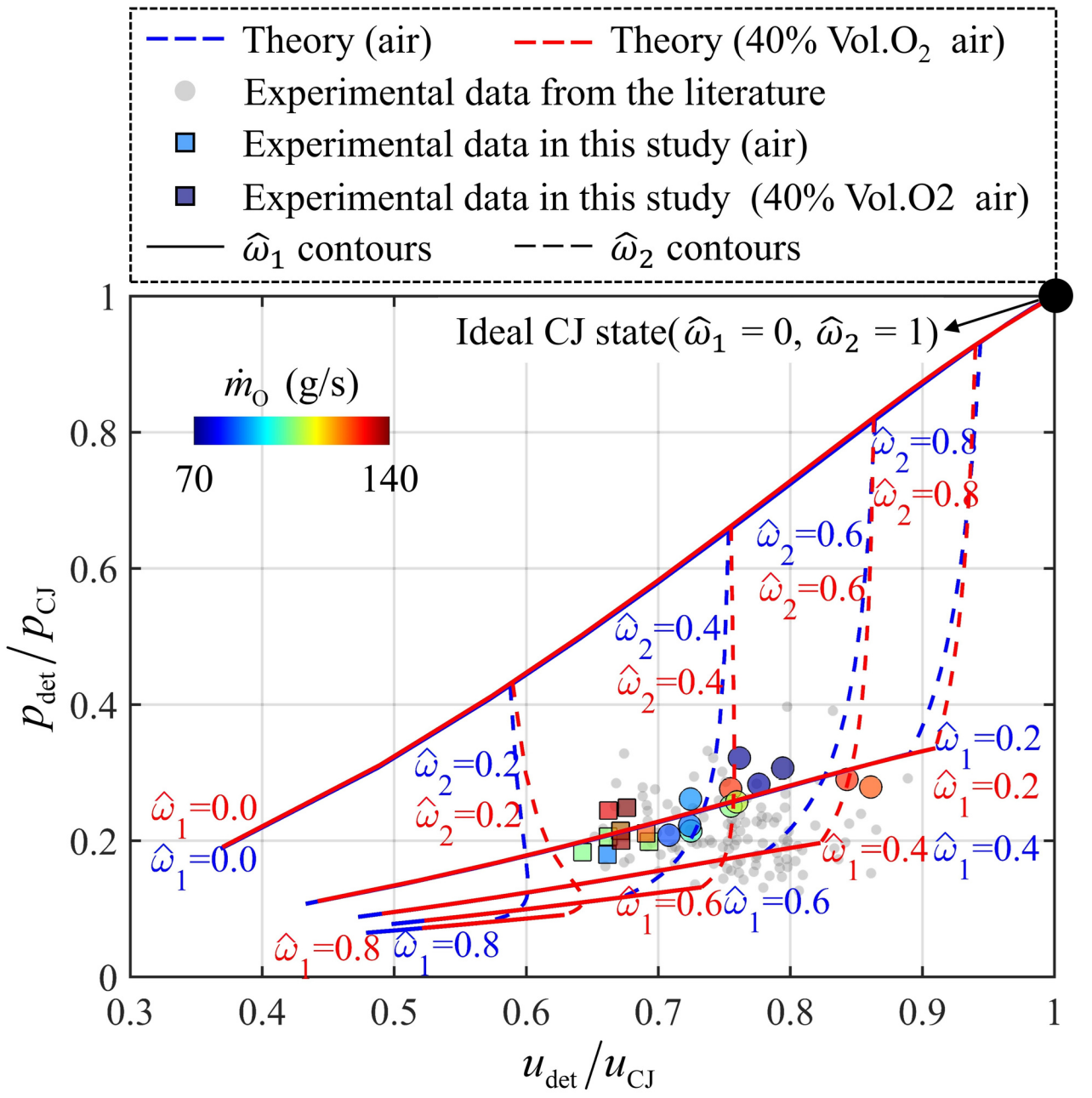}
  \caption{Normalized peak pressure and wave speed of the experimental
  cases together with the calculated dependence on the parasitic and detonation
  fractions.}
  \label{fig:normalized-pv}
\end{figure}

Figure~\ref{fig:normalized-pv} places each operating point in a normalized
propagation-performance space, following the framework of Chacon and
Raman.~\cite{chaconNonIdealPhenomenaRotating2020,RamanARFM2023}
The $x$-axis represents the wave speed $u_{\mathrm{det}}/u_{\mathrm{CJ}}$ and the
$y$-axis represents the peak pressure $p_{\mathrm{det}}/p_{\mathrm{CJ}}$, each normalized by
the CJ value of the corresponding mixture at the fully detonative state ($\hat{\omega}_1=0$, $\hat{\omega}_2=1$).
The solid and dashed curves show how the normalized speed and pressure depend on
the combustion fractions. The curves are evaluated at $1$~bar and $300$~K for the stoichiometric hydrogen
mixture, with air and with $40\%$ oxygen-enriched air as the oxidizer, and serve
as a structural reference for the trends in this space.
Along a solid curve $\hat{\omega}_1$ is held fixed and $\hat{\omega}_2$ is
varied, and the speed and the peak pressure then increase almost linearly with
$\hat{\omega}_2$.
Along a dashed curve $\hat{\omega}_2$ is held fixed and $\hat{\omega}_1$ is
varied, and the peak pressure falls rapidly with $\hat{\omega}_1$ while the
speed changes only slightly.
The blue and red families correspond to air and $40\%$ oxygen-enriched air,
respectively. After normalization, the two families largely coincide, apart from
a somewhat larger speed deficit of the air curves at a given $\hat{\omega}_1$.

The gray points are experimental data collected from other hydrogen combustors
and normalized in the same way.\cite{RamanARFM2023} The colored points are the present
measurements, with circles and squares denoting $40\%$ oxygen-enriched air and
air, and the color encoding the oxidizer mass flow rate.
The present points occupy
$u_{\mathrm{det}}/u_{\mathrm{CJ}}=0.65$--$0.85$ and
$p_{\mathrm{det}}/p_{\mathrm{CJ}}=0.15$--$0.35$, the same region as the gray
points.
They lie in the low-performance region of the space, with their scatter
organized along the directions traced by the two fractions and consistent with
the $\hat{\omega}_1$ and $\hat{\omega}_2$ values returned by the inversion
(Fig.~\ref{fig:heat-release-exp}), showing that nonuniform mixing and the
parasitic and commensal combustion displace the heat release from the ideal
detonation state.

\section{Conclusions}\label{sec:conclusions}

In this study, the numerical simulations have been used to assess the accuracy and identify the
applicability of the previously proposed method for inferring
combustion characteristics in rotating detonation combustors (RDCs) from
high-frequency pressure signals.
The method was then applied to hydrogen-fueled RDC experiments
to analyze wave propagation and heat release across various operating and inlet
conditions.
The main conclusions are as follows:

\begin{enumerate}
\item A Lagrangian particle-tracking method was established to separate the
parasitic, detonation, and commensal fractions from the fuel consumption histories
of individual fluid parcels within the combustor.
Across all the simulation cases, the detonation fraction decreased and the
combined deflagration fraction increased.
Halving the number of injector units in Case~3 changed the propagation mode from a
stable single wave to a co-rotating two-wave mode.
At the same injector geometry, increasing the plenum stagnation temperature in
Case~4 further weakened the waves and dispersed the heat release.

\item The previously proposed pressure-signal inversion estimates $\hat{\omega}_1$ and $\hat{\omega}_2$ from measured peak pressure and wave speed and obtains $\hat{\omega}_3$ from the fuel balance. 
The resulting estimates have been compared with reference fractions from Lagrangian particle tracking.
The overall mean absolute difference
was 4.99 percentage points. The detonation fraction had the smallest mean
absolute difference, at 3.94 percentage points.
In the premixed and nonpremixed Cases~0--3, all three inferred fractions differed from the
Lagrangian values by less than 7 percentage points.
The largest deviations in the parasitic and commensal fractions occurred in
some cases where the tracer history indicated local decoupling between the leading
shock and the reaction zone.

\item The inversion method was applied to a hydrogen-fueled annular combustor operated
with air and with $40\%$ oxygen-enriched air. The air cases exhibited a
counter-rotating two-wave mode or an intermittently unstable single wave.
The oxygen-enriched-air cases sustained a stable single wave.
In the representative stable single-wave case, the measured peak pressure and
wave speed were $72\%$ and $15\%$ below their Chapman--Jouguet values,
respectively.
Among the stable single-wave cases, the inferred parasitic fraction increased
with oxidizer mass flow rate.
At comparable oxidizer mass flow rates, the oxygen-enriched-air cases had a
higher inferred detonation fraction than the unstable air cases.
The measured deficits in peak pressure and wave speed were consistent with the
model predictions for nonideal heat release.
\end{enumerate}

The combustion characteristics evaluation method validated in this study linked measured peak pressure and
wave speed to the deflagration and detonation fractions through Chapman--Jouguet
thermochemistry and fuel conservation.
The use of standard high-frequency pressure sensors made the method
straightforward to implement in RDC experiments.

\begin{acknowledgments}
This work was supported by the National Natural Science Foundation of China
(Grant Nos.~12441201 and 52306152).
\end{acknowledgments}

\section*{Author Declarations}
\subsection*{Conflict of Interest}
The authors have no conflicts to disclose.
\subsection*{Author Contributions}
Yingchen Shi: Conceptualization, Methodology, Investigation, Data curation,
Formal analysis, Writing -- original draft. Wen Dai: Investigation, Software,
Validation, Data curation. Mingyang Bu: Investigation, Validation,
Visualization. Haocheng Wen: Conceptualization, Methodology, Supervision,
Funding acquisition, Writing -- review and editing. Bing Wang: Supervision,
Funding acquisition, Writing -- review and editing. All authors reviewed and
approved the final manuscript.

\section*{Data Availability}
The data that support the findings of this study are available from the
corresponding author upon reasonable request.

\appendix
\section{Estimation of the Detonation Heat Release Rate Threshold}
\label{app:threshold}
\renewcommand{\theequation}{\Alph{section}\arabic{equation}}

\begin{figure}[!htbp]
  \centering
  \includegraphics[width=0.80\linewidth]{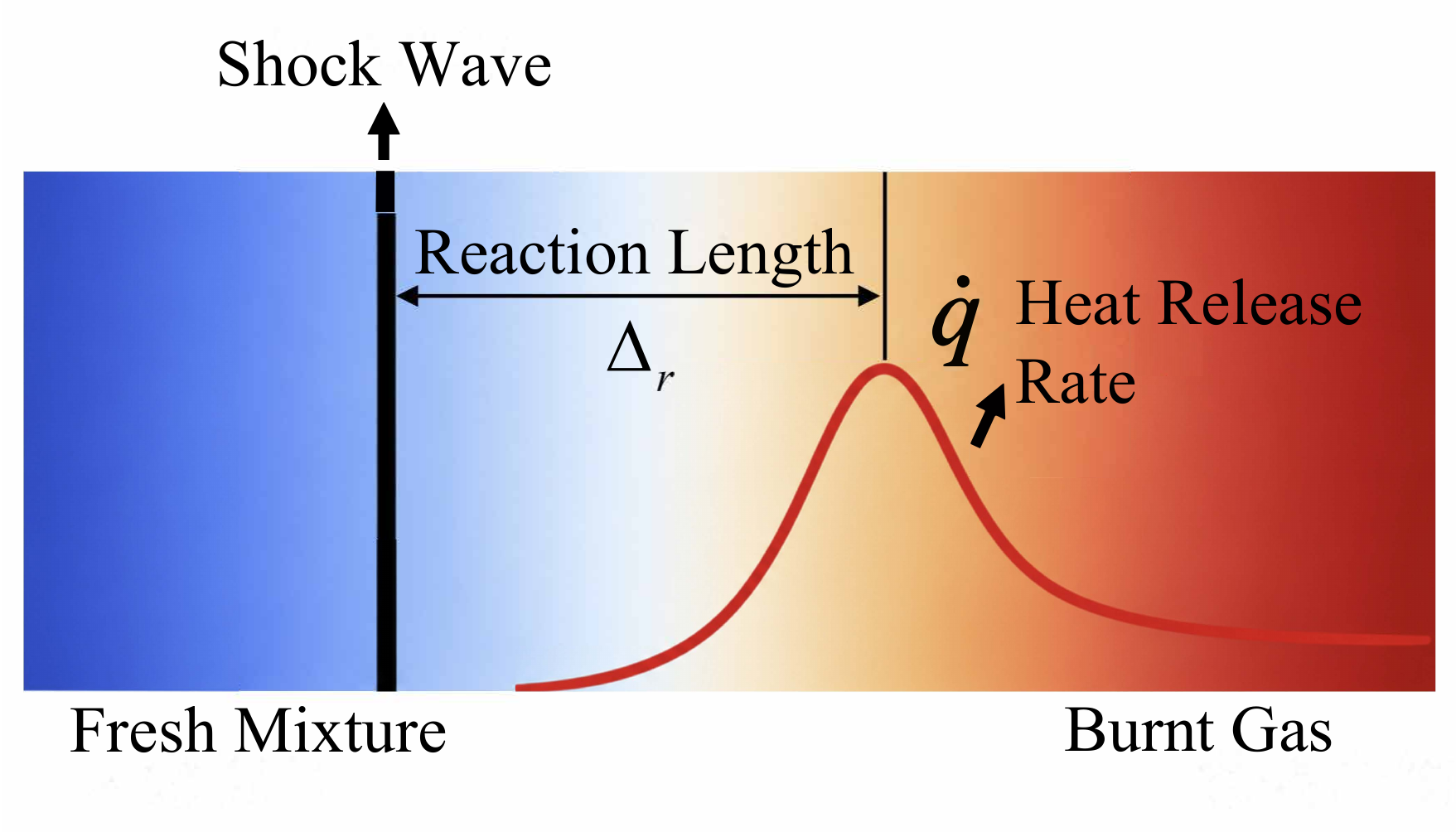}
  \caption{Schematic of the flow structure in the detonation-fixed frame.
  The characteristic distance $\Delta_r$ extends from the leading shock
  to the location of maximum heat release rate $\dot{q}$.}
  \label{fig:detonation-heat-release-threshold}
\end{figure}

The specific value of the threshold depends on the mixture state, the
reaction kinetics, and the numerical resolution, and it should not be
regarded as a universal physical constant.
To provide an order-of-magnitude reference for the criterion value adopted in
this study, the characteristic volumetric heat release rate is estimated in
the detonation-fixed reference frame of
Fig.~\ref{fig:detonation-heat-release-threshold} as the ratio of the chemical
energy releasable per unit volume of mixture to the characteristic convective
time behind the front,
\begin{equation}
  \dot{q}_{\mathrm{ref}}=\frac{\rho q u_{\mathrm{VN}}}{\Delta_r},
  \label{eq:HRR_threshold_estimate}
\end{equation}
where $\rho$ is the mixture density, $q$ the chemical energy released per
unit mass of mixture, $u_{\mathrm{VN}}$ the gas velocity relative to the front
in the von Neumann state, and
$\Delta_r$ the characteristic distance from the detonation front to the location of
maximum heat release.

For the stoichiometric hydrogen--air detonation considered in this study, the
mixture density in the von Neumann state behind the leading shock is
$\rho\sim10^{0}\ \mathrm{kg\,m^{-3}}$, the chemical heat release per unit mass
of mixture is taken as $q\sim10^{6}\ \mathrm{J\,kg^{-1}}$, the characteristic
convective velocity of the gas behind the front is
$u_{\mathrm{VN}}\sim10^{2}\ \mathrm{m/s}$, and the distance from the detonation
front to the location of maximum heat release rate is
$\Delta_r\sim10^{-4}\ \mathrm{m}$. Substituting these values yields
$\dot{q}_{\mathrm{ref}}\sim10^{12}\ \mathrm{J\,m^{-3}\,s^{-1}}$, which is the
order of magnitude of the threshold
$\dot{q}_{\mathrm{th}}=10^{12}\ \mathrm{J\,m^{-3}\,s^{-1}}$ adopted in
Sec.~\ref{sec:method-a}.

\section{Validation of the Numerical Method}
\label{app:validation}

\begin{figure}[!htbp]
  \centering
  \includegraphics[width=\linewidth]{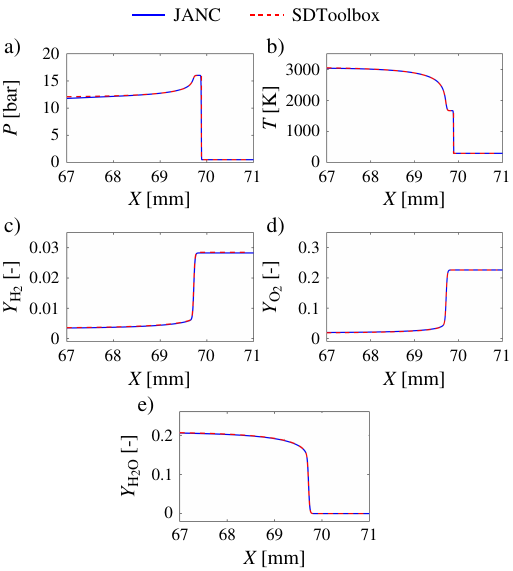}
  \caption{One-dimensional ZND structure of a stoichiometric hydrogen--air
  detonation at $0.5$~bar and $300$~K computed with the present solver and
  with SDToolbox: (a) pressure, (b) temperature, (c) H$_2$ mass fraction,
  (d) O$_2$ mass fraction, and (e) H$_2$O mass fraction.}
  \label{fig:znd-validation}
\end{figure}

The numerical method used in this study has already been validated against
reference solutions for a range of canonical combustion flows, including
single- and multi-species shock tubes, two-dimensional detonation tubes, and
rotating detonation combustors~\cite{WEN2026JANC}.
Here, the one-dimensional ZND structure of a detonation is considered as a
further check.
Figure~\ref{fig:znd-validation} compares the pressure, temperature, and
species mass fractions obtained with the present solver and with
SDToolbox~\cite{edl_sdtoolbox_2023} for a stoichiometric hydrogen--air mixture
at an initial pressure of $0.5$~bar and an initial temperature of $300$~K,
both evaluated at the same detonation wave speed.
The two sets of results agree closely throughout the shock, induction, and
reaction zones, which confirms the accuracy of the numerical method.

\section{Grid-Independence Study}
\label{app:grid}

\begin{figure}[!tb]
  \centering
  \includegraphics[width=0.85\linewidth]{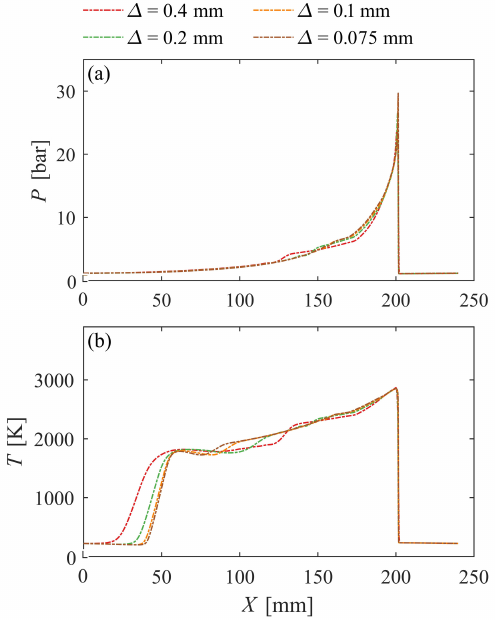}
  \caption{Pressure and temperature distributions along the line $y=10$~mm
  computed with four grid resolutions for Case~0: (a) pressure and
  (b) temperature. The legend gives the cell size $\Delta$ in mm.}
  \label{fig:grid-independence}
\end{figure}

To ensure that the numerical results do not depend on the grid resolution, a
grid-independence study was carried out for Case~0, the premixed baseline,
using four uniform Cartesian grids with cell sizes of $\Delta=0.4$, $0.2$,
$0.1$, and $0.075$~mm, which correspond to approximately $0.12$, $0.48$,
$1.92$, and $3.4$ million cells, respectively.
Figure~\ref{fig:grid-independence} compares the pressure and temperature
distributions sampled along the line $y=10$~mm.
The solutions converge as the grid is refined: relative to the solution on
the finest grid, the deviations are about $8\%$ for $\Delta=0.4$~mm, $4\%$ for
$\Delta=0.2$~mm, and within $2\%$ for $\Delta=0.1$~mm. The $\Delta=0.1$~mm
solution is essentially indistinguishable from the $0.075$~mm solution.
Grids of comparable resolution have also been shown to resolve the main
macroscopic features of rotating detonation flow fields.\cite{Sato2023Frontiers}
Balancing accuracy against computational cost, a cell size of
$\Delta=0.1$~mm is therefore adopted for all simulations reported in this
study.

\bibliography{references}
\end{document}